\documentclass[aps,prl,twocolumn,superscriptaddress,showpacks]{revtex4-2}

\usepackage{comment}
\usepackage[colorlinks, citecolor=red]{hyperref}
\usepackage{hyperref}
\usepackage[utf8]{inputenc}
\usepackage[T1]{fontenc}    %
\usepackage[english]{babel}
\usepackage[pdftex]{graphicx}
\usepackage{amsmath,amssymb,amsthm,bbm, mathtools} %
\usepackage{mathrsfs}
\usepackage{tikz}   %
\usepackage[normalem]{ulem}
\allowdisplaybreaks

\renewcommand{\vec}[1]{\boldsymbol{#1}}

\begin{document}

\title{Lattice-Strain-Induced Magnetoresistance from Decohering Quantum Geometry}

\author{Ping Ma}
\thanks{These authors contributed equally to this work.}
\affiliation{Key Laboratory of Magnetism and Magnetic Functional Materials (Lanzhou University), Ministry of Education, Lanzhou 730000, P. R. China}

\author{Yu Miao}
\thanks{These authors contributed equally to this work.}
\affiliation{Basic Subjects Department, Lanzhou Institute of Technology, Lanzhou 730000, P. R. China}

\author{Yubo Su}
\thanks{These authors contributed equally to this work.}
\affiliation{Key Laboratory of Magnetism and Magnetic Functional Materials (Lanzhou University), Ministry of Education, Lanzhou 730000, P. R. China}

\author{Yongzuo Wang}
\affiliation{Key Laboratory of Magnetism and Magnetic Functional Materials (Lanzhou University), Ministry of Education, Lanzhou 730000, P. R. China}

\author{Yanqing Feng}
\affiliation{International Center for Quantum Materials, Beijing Institute of Technology, Zhuhai, 519000, P. R. China}

\author{Ke Li}
\affiliation{Key Laboratory of Magnetism and Magnetic Functional Materials (Lanzhou University), Ministry of Education, Lanzhou 730000, P. R. China}

\author{Xian-Peng Zhang}
\email{ zhangxianpeng91@gmail.com}
\affiliation{Key Laboratory of Advanced Optoelectronic Quantum Architecture and Measurement (MOE), and School of Physics, Beijing Institute of Technology, Beijing, 100081, P. R. China}

\affiliation{International Center for Quantum Materials, Beijing Institute of Technology, Zhuhai, 519000, P. R. China}

\author{Wanxiang Feng}
\email{wxfeng@bit.edu.cn}
\affiliation{Key Laboratory of Advanced Optoelectronic Quantum Architecture and Measurement (MOE), and School of Physics, Beijing Institute of Technology, Beijing, 100081, P. R. China}

\author{Cunxu Gao}
\email{gaocunx@lzu.edu.cn}
\affiliation{Key Laboratory of Magnetism and Magnetic Functional Materials (Lanzhou University), Ministry of Education, Lanzhou 730000, P. R. China}

\date{\today}

\begin{abstract}
Magnetoresistance provides a fundamental probe of the interplay between magnetism and charge transport and underpins modern spintronic technologies. Most anisotropic magnetoresistance effects originate from the coupling of magnetization with charge current, electron spin, or orbital angular momentum. Here, we report a previously unexplored lattice-strain-induced magnetoresistance arising from the coupling between magnetization and a non-magnetic lattice degree of freedom. In epitaxial ferromagnetic Fe$_{85}$Mn$_{15}$ and Fe$_{50}$Co$_{50}$ films, the magnetoresistance evolves systematically with thickness-dependent lattice strain, while its characteristic angular dependence is determined by the coupling between magnetization and strain, in excellent agreement with phenomenological vector-order theory. Microscopically, we identify decohering quantum geometry as the underlying mechanism, whereby impurity scattering induces quantum decoherence of strain-generated Rashba spin–orbit coupling in the presence of an exchange field. Our results establish lattice strain as a non-magnetic degree of freedom for generating magnetoresistance and reveal a quantum-geometric mechanism that connects lattice deformation, magnetism, and charge transport.
\end{abstract}

\maketitle

\begin{figure*}[htbp]
	\centering
	\includegraphics[width=15.5 cm]{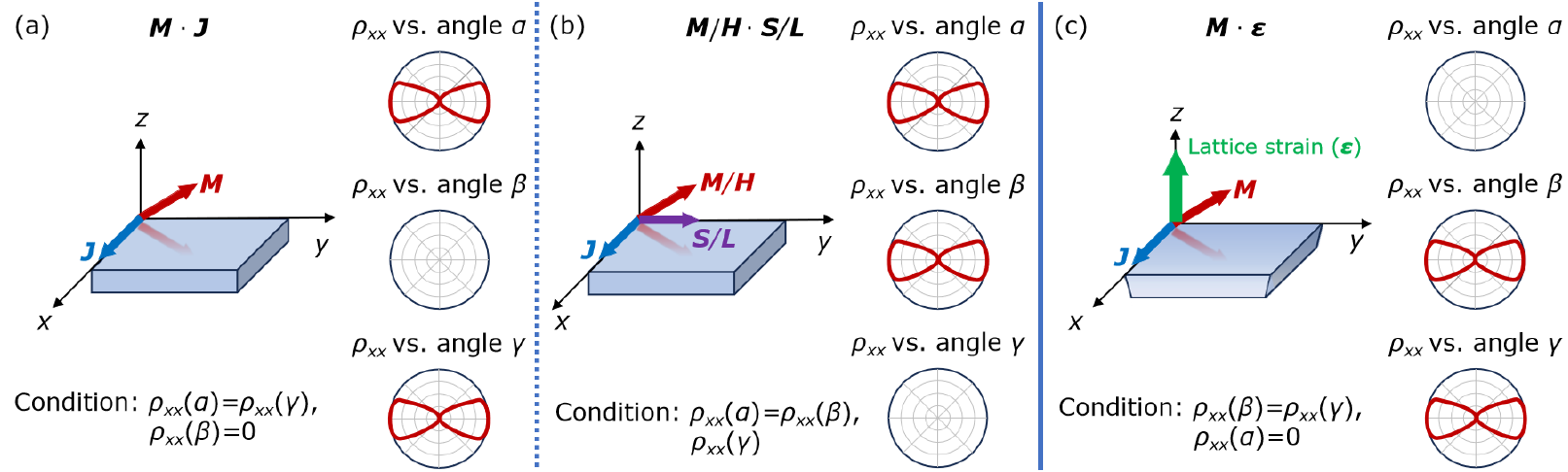}
	\caption{Characteristic angular dependences of MR effects. Here, $\alpha$, $\beta$, and $\gamma$ denote the angles between the magnetization $\vec{M}$ (or magnetic field $\vec{H}$) and the $x$, $z$, and $z$ axes when it rotates within the $xy$, $yz$, and $zx$ planes, respectively. (a) Conventional AMR, governed by the relative orientation between the magnetization $\vec{M}$ and charge-current density $\vec{J}$, with $\rho_{xx}(\alpha)=\rho_{xx}(\gamma)$ and $\rho_{xx}(\beta)=0$. (b) Spin- and orbital-related MRs, governed by the coupling of magnetization/external field $\vec{M}/\vec{H}$ with spin/orbital angular momentum $\vec{S}/\vec{L}$, with $\rho_{xx}(\alpha)=\rho_{xx}(\beta)$ and $\rho_{xx}(\gamma)=0$. (c) LMR reported in this work, governed by the coupling between magnetization $\vec{M}$ and the out-of-plane lattice strain $\vec{\varepsilon}$, with $\rho_{xx}(\beta)=\rho_{xx}(\gamma)$ and $\rho_{xx}(\alpha)=0$.}
	\label{Fig1}
\end{figure*}

The magnetoresistance (MR) effect, in which the electrical resistance of a material changes in response to a magnetic field, has been a central topic in condensed-matter physics since its discovery in 1857 \cite{Thomson_1857}. Landmark examples include anisotropic magnetoresistance (AMR) \cite{Smit1951,McGuirePotter1975}, giant magnetoresistance (GMR) \cite{Baibich1988,Binasch1989}, and tunneling magnetoresistance (TMR) \cite{Julliere1975,Moodera1995,MiyazakiTezuka1995}, which have also underpinned modern magnetic data-storage technologies. In AMR, the longitudinal resistivity depends on the relative orientation of the magnetization $\vec{M}$ and the charge-current density $\vec{J}$ [Fig.~\ref{Fig1}\textcolor{red}{(a)}], originating from spin–orbit-coupling-induced anisotropic scattering in ferromagnets. GMR and TMR extend magnetization-dependent transport to multilayer structures containing two ferromagnetic layers, whose resistance depends on the relative alignment of their magnetizations through spin-dependent scattering and tunneling, respectively. These canonical effects establish magnetization as a key vector degree of freedom governing charge transport.

More recently, the discovery of spin- and orbital-related MR effects has considerably expanded this framework by introducing additional angular-momentum degrees of freedom [Fig.~\ref{Fig1}\textcolor{red}{(b)}]. In spin Hall magnetoresistance (SMR), for example, the resistivity is governed by the relative orientation of the spin accumulation $\vec{S}$ and the magnetization $\vec{M}$ through spin Hall and inverse spin Hall processes \cite{chen2013theory,zhang2019theory,nakayama2013spin,PhysRevLett.112.236601,kim2016spin}. Related effects, including Rashba–Edelstein magnetoresistance (REMR) \cite{nakayama2016rashba}, spin–orbit magnetoresistance (SOMR) \cite{Zhou_2018}, and anomalous Hall magnetoresistance (AHMR) \cite{yang2018anomalous}, likewise arise from the interplay between $\vec{M}$ and spin degrees of freedom through distinct charge–spin conversion mechanisms. Extending this concept to orbital angular momentum gives rise to orbital Rashba–Edelstein magnetoresistance (OREMR), governed by the coupling between $\vec{M}$ and $\vec{L}$ \cite{ding2022observation}. Spin and orbital precession under an external magnetic field further produce Hanle magnetoresistance (HMR) and orbital Hanle magnetoresistance (OHMR), involving $\vec{H}\cdot\vec{S}$ and $\vec{H}\cdot\vec{L}$ couplings, respectively \cite{golovach2013hanle,wu2016hanle,sala2023orbital}. These advances reveal a broader principle: distinct MR responses can emerge when charge transport couples to different vector degrees of freedom. Whether a non-magnetic structural degree of freedom can play an analogous role and generate a distinct MR response, however, remains largely unexplored.

Here, we report a lattice-strain-induced magnetoresistance (LMR) arising from the coupling between the magnetization $\vec{M}$ and the non-magnetic lattice strain $\vec{\varepsilon}$ [Fig.~\ref{Fig1}\textcolor{red}{(c)}]. We observe LMR in thickness-tuned epitaxial ferromagnetic  Fe$_{85}$Mn$_{15}$ and Fe$_{50}$Co$_{50}$ films, with the MR magnitude quantitatively tracking the evolution of lattice strain with film thickness. By extending phenomenological vector-order theory to incorporate magnetization, crystal, and strain vectors, we show that the $\vec{M}\cdot\vec{\varepsilon}$ coupling produces a characteristic angular dependence distinct from those of established MR effects. Microscopically, the effect originates from impurity-induced decoherence of strain-generated Rashba spin–orbit coupling in the presence of an exchange field. The out-of-plane component of the exchange field controls the longitudinal transport response, whereas the in-plane component produces essentially no resistivity change, naturally accounting for the observed angular dependence. The opposite LMR signs in Fe$_{85}$Mn$_{15}$ and Fe$_{50}$Co$_{50}$ further reflect their opposite strain states and the corresponding responses of the out-of-plane exchange field. Our results establish lattice strain as a non-magnetic degree of freedom for magnetoresistive transport and extend the landscape of MR beyond conventional spin and orbital degrees of freedom.

\begin{figure*}[t] 
	\centering
	\includegraphics[width=0.8\textwidth]{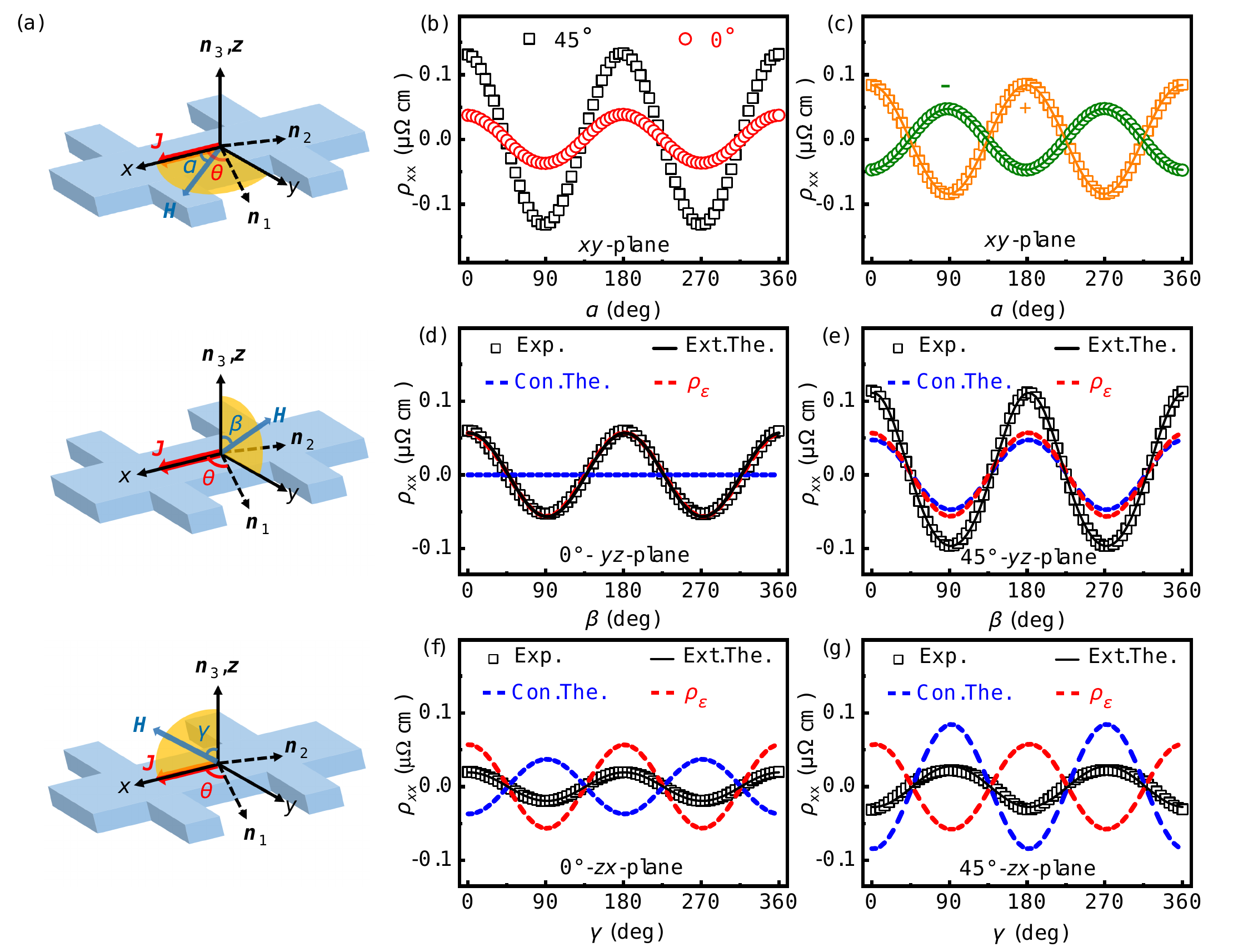}
	\caption{Angular-dependent longitudinal resistivity of a 10-nm-thick Fe$_{85}$Mn$_{15}$ film under a 9 T magnetic field. (a) Schematics of the measurement geometries. The charge-current density $\vec{J}$ is applied along the $x$ axis in the (001) plane, with the crystallographic directions [100], [010], and [001] denoted by $\vec{n}_1$, $\vec{n}_2$, and $\vec{n}_3$, respectively. The angle $\theta$ is defined between $\vec{J}$ and $\vec{n}_1$. The magnetic field $\vec{H}$ rotates in the $xy$, $yz$, and $zx$ planes, with $\alpha$, $\beta$, and $\gamma$ denoting its angles relative to the $x$, $z$, and $z$ axes, respectively. (b) In-plane MR measured with $\vec{J}$ along the [100] ($\theta=0^\circ$) and [110] ($\theta=45^\circ$) directions. (c) Half-sum (orange squares) and half-difference (green circles) of the two MR curves in (b), used to extract the parameters of the order-vector theory. (d)–(g) Out-of-plane MR measured at $\theta=0^\circ$ and $45^\circ$. Black open squares represent the experimental data, blue dashed lines the predictions of the conventional order-vector theory, and red dashed lines the anomalous twofold component $\rho_{\varepsilon}$ obtained from the difference between experiment and theory. Black solid lines are the results of the extended vector-order theory incorporating the additional lattice-strain contribution and show excellent agreement with experiment. The background resistivity has been subtracted from all MR data.}
	\label{Fig2}
\end{figure*}

The epitaxial growth and structural characterization of Fe$_{85}$Mn$_{15}$ films are described in Appendix A, while those of Fe$_{50}$Co$_{50}$ films, prepared using the same methodology, have been reported previously \cite{Wang_2023}. Figure~\ref{Fig2}\textcolor{red}{(a)} illustrates the geometry for the angular-dependent MR measurements. The films lie in the $xy$ plane, defined as the in-plane geometry, while the $yz$ and $zx$ planes define the two out-of-plane geometries. The charge-current density $\vec{J}$ is applied along the $x$ axis at an angle $\theta$ with respect to the crystallographic axis $\vec{n}_1$ ([100]). The applied magnetic field $\vec{H}$ is sufficiently strong to saturate the magnetization, such that $\vec{M}\parallel\vec{H}$. Within the conventional order-vector theory of AMR \cite{miao2024anisotropic}, the angular dependence of the longitudinal resistivity $\rho_{xx}$ in a cubic single crystal can be expressed in terms of three independent parameters, $\rho_1$, $\rho_2$, and $\rho_3$:
\begin{align}
\rho_{xx}(\alpha) &= \rho_1 \cos 2\alpha + \rho_2 \cos(2\alpha + 4\theta) + \rho_3 \cos(4\alpha + 4\theta), \label{eq:con.the.rho-alpha} \\
\rho_{xx}(\beta) &= \frac{1}{2} \rho_2 (\cos 4\theta - 1) \cos 2\beta \notag \\
&\quad - \frac{1}{2} \rho_3 (\cos 4\theta - 1) \cos 2\beta, \label{eq:con.the.rho-beta} \\
\rho_{xx}(\gamma) &= -\rho_1 \cos 2\gamma - \frac{1}{2} \rho_2 (\cos 4\theta + 1) \cos 2\gamma \notag \\
&\quad - \frac{1}{2} \rho_3 (\cos 4\theta - 1) \cos 2\gamma. \label{eq:con.the.rho-gamma}
\end{align}
Here, $\alpha$, $\beta$, and $\gamma$ denote the angles of $\vec{M}$ with respect to the $x$, $z$, and $z$ axes, respectively. The three parameters can be determined entirely from the in-plane MR measured along two crystallographic directions, for example, $\theta=0^\circ$ and $45^\circ$, using Eq. \eqref{eq:con.the.rho-alpha}. Equations \eqref{eq:con.the.rho-beta} and \eqref{eq:con.the.rho-gamma} then provide parameter-free predictions for the corresponding twofold out-of-plane MR responses \cite{miao2023temperature}.

We first analyze the in-plane resistivity $\rho_{xx}(\alpha)$ of a 10-nm-thick Fe$_{85}$Mn$_{15}$ film [Fig. \ref{Fig2}\textcolor{red}{(b)}]. By fitting the half-sum and half-difference of the MR curves measured at $\theta=0^\circ$ and $45^\circ$ [Fig. \ref{Fig2}\textcolor{red}{(c)}], i.e., $\rho_1\cos2\alpha$ and $\rho_2\cos2\alpha+\rho_3\cos4\alpha$, we obtain $\rho_1=0.0842~\mu\Omega\cdot\mathrm{cm}$, $\rho_2=-0.0470~\mu\Omega\cdot\mathrm{cm}$, and $\rho_3=0.0002~\mu\Omega\cdot\mathrm{cm}$. These parameters are expected to fully determine the conventional AMR expected in the two out-of-plane geometries. However, the measured $\rho_{xx}(\beta)$ and $\rho_{xx}(\gamma)$ deviate markedly from these predictions [Figs. \ref{Fig2}\textcolor{red}{(d)}–\ref{Fig2}\textcolor{red}{(g)}]. Subtracting the conventional AMR contribution reveals a robust twofold residual, with essentially the same angular symmetry, in all four out-of-plane measurements ($yz$ and $zx$ planes at $\theta=0^\circ$ and $45^\circ$). We denote its amplitude by $\rho_{\varepsilon}$ and obtain an average value of $0.0567\mu\Omega\cdot\mathrm{cm}$. The persistence of this residual across different crystallographic orientations, together with its absence in the in-plane geometry, identifies an additional MR contribution beyond conventional cubic AMR.

The additional MR component exhibits a distinctive angular symmetry: identical twofold responses for the two out-of-plane rotations, $\rho_{xx}(\beta)=\rho_{xx}(\gamma)$, but no corresponding in-plane response, $\rho_{xx}(\alpha)=0$ [Fig. \ref{Fig1}\textcolor{red}{(c)}]. This symmetry is fundamentally different from that of conventional AMR, governed by the relative orientation of the magnetization $\vec{M}$ and the current density $\vec{J}$, for which $\rho_{xx}(\alpha)=\rho_{xx}(\gamma)$ and $\rho_{xx}(\beta)=0$ [Fig. \ref{Fig1}\textcolor{red}{(a)}]. It also differs from spin- and orbital-related MR effects \cite{Zhu_2025}, which arise from the coupling of $\vec{M}$ or $\vec{H}$ to the spin $\vec{S}$ or orbital angular momentum $\vec{L}$ and typically satisfy $\rho_{xx}(\alpha)=\rho_{xx}(\beta)$ and $\rho_{xx}(\gamma)=0$ [Fig. \ref{Fig1}\textcolor{red}{(b)}].

These distinct symmetry fingerprints can be unified within the two-vector framework \cite{wang2023theory}, in which the longitudinal resistivity is approximated as $\rho_{xx}\approx\rho_0+\Delta\rho_1m_x^2+\Delta\rho_2m_z^2$, where $m_x$ and $m_z$ are the Cartesian components of the unit magnetization vector $\vec{m}$. Conventional AMR corresponds approximately to $\Delta\rho_1\approx\Delta\rho_2$, whereas spin- and orbital-related MR effects are characterized by $\Delta\rho_2\approx0$. In contrast, the additional MR observed here falls into the previously unexplored regime $\Delta\rho_1\approx0$, naturally yielding equivalent out-of-plane responses with no in-plane counterpart. Alternative mechanisms can also be excluded. The geometric size effect generally produces a higher resistance for magnetization along the in-plane $y$ direction than along the out-of-plane $z$ direction \cite{Chen_1972,PhysRevB.93.075309,Mai_2026}, opposite to the behavior observed here. Furthermore, field-dependent measurements (Supplemental Note S2 \cite{SM}) show that the amplitude of the additional MR remains essentially unchanged with magnetic-field strength, ruling out ordinary MR \cite{Hsu2004Substrate,PhysRevB.98.024422}. The observed angular symmetry therefore represents a distinct MR response that cannot be explained by established magnetoresistance mechanisms.

To identify the physical origin of the additional MR, we systematically investigated Fe$_{85}$Mn$_{15}$ films with thicknesses ranging from 3 to 40 nm. Representative MR data for the 3- and 40-nm-thick films are provided in Supplemental Note S3 \cite{SM}. As summarized in Fig. \ref{Fig3}\textcolor{red}{(a)}, $\rho_{\varepsilon}$ is largest in the thinnest films and progressively decreases with increasing thickness, suggesting a connection to epitaxial lattice strain. We therefore determined the lattice constants by high-resolution x-ray diffraction (HRXRD) and evaluated the out-of-plane compressive strain relative to the bulk lattice constant \cite{PhysRevB.68.224407} (Supplemental Note S4 \cite{SM}). The strain exhibits nearly the same thickness dependence as $\rho_{\varepsilon}$ [Fig. \ref{Fig3}\textcolor{red}{(a)}], revealing a close correlation between the additional MR and epitaxial strain. We further examined epitaxial Fe$_{50}$Co$_{50}$ films with thicknesses ranging from 6 to 43.8 nm [Fig. \ref{Fig3}\textcolor{red}{(b)}], with representative MR data shown in Supplemental Note S5 \cite{SM}. In contrast to Fe$_{85}$Mn$_{15}$, $\rho_{\varepsilon}$ is negative in Fe$_{50}$Co$_{50}$, while its magnitude $|\rho_{\varepsilon}|$ again closely tracks the evolution of the out-of-plane lattice strain. Moreover, Fe$_{50}$Co$_{50}$ exhibits more rapid strain relaxation: above 26.8 nm, the lattice constant becomes nearly thickness independent, the residual strain approaches zero, and $\rho_{\varepsilon}$ concomitantly vanishes. The close correspondence between the magnitude of $\rho_{\varepsilon}$ and lattice strain in two distinct ferromagnetic materials, together with the disappearance of $\rho_{\varepsilon}$ upon strain relaxation, identifies lattice strain as the key structural parameter controlling this MR response. Combined with its characteristic angular symmetry, these observations point to a distinct MR arising from the coupling between the magnetization $\vec{M}$ and the out-of-plane lattice strain $\vec{\varepsilon}$ [Fig. \ref{Fig1}\textcolor{red}{(c)}], which we refer to as the LMR.

\begin{figure}[t!]
	\centering
	\includegraphics[width=9 cm]{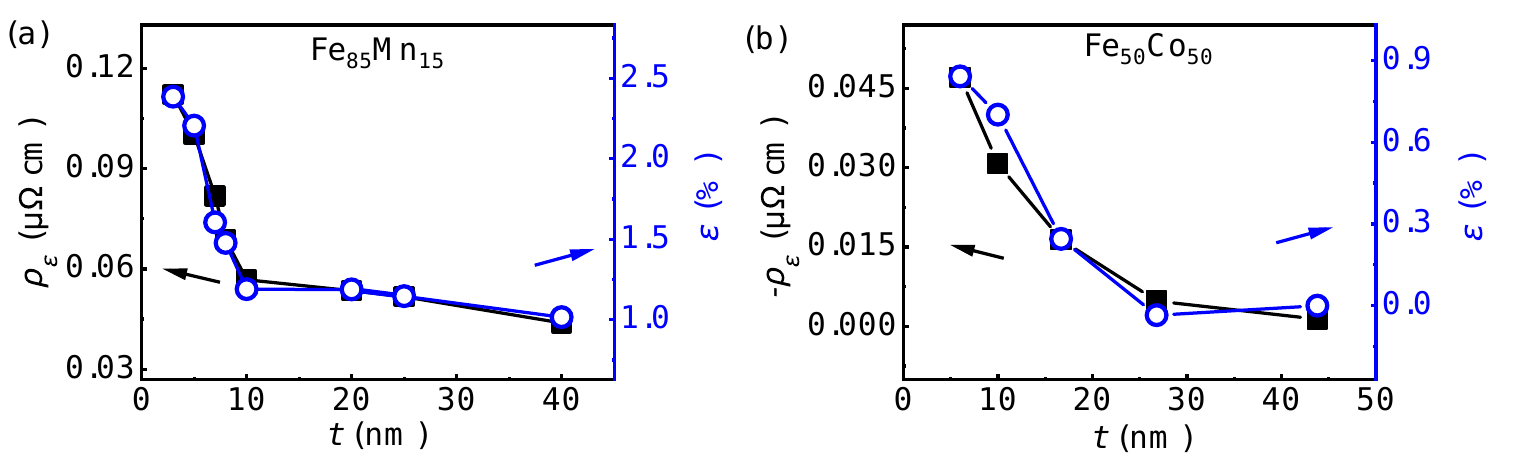}
	\caption{Thickness dependence of LMR $\rho_{\varepsilon}$ (black squares) and out-of-plane lattice strain $\varepsilon$ (blue circles) in (a) Fe$_{85}$Mn$_{15}$ and (b) Fe$_{50}$Co$_{50}$ films.}
	\label{Fig3}
\end{figure}

To account for the observed LMR, we extend the conventional vector-order theory for cubic single crystals \cite{miao2024anisotropic} by introducing a uniaxial lattice-strain vector $\vec{\varepsilon}$. In the presence of the unit magnetization vector $\vec{m}$, the crystallographic directions $\vec{n}_1$, $\vec{n}_2$, and $\vec{n}_3$, and the strain vector $\vec{\varepsilon}$, the electric field $\vec{E}$ induced by an applied current density $\vec{J}$ takes the general form
\begin{equation}
\vec{E} = \overset{\scalebox{0.7}{$\overleftrightarrow{}$}}{\rho} (\vec{m}, \vec{n}_1, \vec{n}_2, \vec{n}_3, \vec{\varepsilon}) \vec{J},
\label{eq:E-J-1}
\end{equation} 
where $\overset{\scalebox{0.7}{$\overleftrightarrow{}$}}{\rho}(\vec{m},\vec{n}_1,\vec{n}_2,\vec{n}_3,\vec{\varepsilon})$ is a rank-2 resistivity tensor constructed from linear combinations of 15 possible Cartesian tensors: $\vec{m}\vec{m}$, $\vec{n}_1\vec{n}_1$, $\vec{n}_2\vec{n}_2$, $\vec{n}_3\vec{n}_3$, $\vec{\varepsilon}\vec{\varepsilon}$, $\vec{m}\vec{n}_1$, $\vec{m}\vec{n}_2$, $\vec{m}\vec{n}_3$, $\vec{m}\vec{\varepsilon}$, $\vec{n}_1\vec{n}_2$, $\vec{n}_1\vec{n}_3$, $\vec{n}_1\vec{\varepsilon}$, $\vec{n}_2\vec{n}_3$, $\vec{n}_2\vec{\varepsilon}$, and $\vec{n}_3\vec{\varepsilon}$ \cite{zhang2016new,wang2023theory}. These Cartesian tensors are reducible and can be decomposed into irreducible scalar, vector, and traceless symmetric-tensor components \cite{Sakurai_Tuan_1994}. The most general electric-field response to $\vec{J}$ can be written as
\begin{align}
\vec{E} &= \rho_0 \vec{J} + \bigg[ B_0\vec{m} + \sum_{i=1}^3 B_i\vec{n}_i + C_0\vec{\varepsilon} + C_4(\vec{m} \times \vec{\varepsilon}) \notag \\
&\quad + \sum_{i=1}^3 B_{3+i}(\vec{m} \times \vec{n}_i) + \sum_{i=1}^3 C_i(\vec{\varepsilon} \times \vec{n}_i) \bigg] \times \vec{J} \notag \\
&\quad + \sum_{i=1}^3 A_i \left[ (\vec{J} \cdot \vec{m})\vec{n}_i + (\vec{J} \cdot \vec{n}_i)\vec{m} \right] + \sum_{i=1}^3 A_{i+3} \left[ (\vec{J} \cdot \vec{n}_i)\vec{n}_i \right] \notag \\
&\quad + A_7 \left[ (\vec{J} \cdot \vec{n}_1)\vec{n}_2 + (\vec{J} \cdot \vec{n}_2)\vec{n}_1 \right] \notag \\
&\quad + A_8 \left[ (\vec{J} \cdot \vec{n}_1)\vec{n}_3 + (\vec{J} \cdot \vec{n}_3)\vec{n}_1 \right] \notag \\
&\quad + A_9 \left[ (\vec{J} \cdot \vec{n}_2)\vec{n}_3 + (\vec{J} \cdot \vec{n}_3)\vec{n}_2 \right] + A_0(\vec{J} \cdot \vec{m})\vec{m} \notag \\
&\quad + D_0(\vec{m} \cdot \vec{\varepsilon})\vec{J} + D_1(\vec{m} \cdot \vec{J})\vec{\varepsilon} \notag \\
&\quad + D_2(\vec{n}_1 \cdot \vec{J})\vec{\varepsilon} + D_3(\vec{\varepsilon} \cdot \vec{n}_3)\vec{J},
\label{eq:E-J-2}
\end{align}
where $\rho_0$, $A_k$ ($k = 0,\dots,9$), $B_l$ ($l = 0,\dots,6$), $C_n$ ($n = 0,\dots,3$), and $D_q$ ($q = 0,\dots,3$) are material-dependent coefficients. The longitudinal resistivity is obtained by projecting $\vec{E}$ onto the current direction:
\begin{align}
\rho_{xx} &= \vec{E} \cdot \hat{x}/\vec{J} \notag \\
&= \left( \rho_0 + A_0 m_x^2 + A_4 n_{1x}^2 + A_5 n_{2x}^2 \right) \notag \\
&\quad + \left( 2A_1 m_x n_{1x} + 2A_2 m_{x} n_{2x} \right) \notag \\
&\quad + 2A_7 n_{1x} n_{2x} + D_0 m_z + D_3.
\label{eq:ext.the.rho_xx}
\end{align}
After a series of algebraic manipulations (see Supplemental Note S6 \cite{SM}), the angular dependence becomes
\begin{align}
\rho_{xx}(\alpha) &= \rho_1 \cos 2\alpha + \rho_2 \cos(2\alpha + 4\theta) + \rho_3 \cos(4\alpha + 4\theta), \label{eq:ext.the.rho_xx-alpha} \\
\rho_{xx}(\beta) &= \frac{1}{2}\rho_2 (\cos 4\theta - 1)\cos 2\beta \notag \\
&\quad - \frac{1}{2}\rho_3 (\cos 4\theta - 1)\cos 2\beta + \rho_{9} \cos 2\beta, \label{eq:ext.the.rho_xx-beta} \\
\rho_{xx}(\gamma) &= -\rho_1 \cos 2\gamma - \frac{1}{2}\rho_2 (\cos 4\theta + 1)\cos 2\gamma \notag \\
&\quad - \frac{1}{2}\rho_3 (\cos 4\theta - 1)\cos 2\gamma + \rho_{9} \cos 2\gamma. \label{eq:ext.the.rho_xx-gamma}
\end{align}

The extended vector-order theory reveals that the coupling between $\vec{m}$ and $\vec{\varepsilon}$ introduces an additional twofold term, $\rho_{9}\cos 2\beta$ or $\rho_{9}\cos 2\gamma$, exclusively in the out-of-plane MR. Importantly, this contribution has the same coefficient $\rho_{9}$ for both out-of-plane geometries and is independent of the crystallographic orientation $\theta$, while no corresponding term appears in the in-plane MR. These symmetry characteristics are in excellent agreement with the additional MR components observed experimentally in Figs. \ref{Fig2}\textcolor{red}{(d)}–\ref{Fig2}\textcolor{red}{(g)}, providing a theoretical basis for identifying the observed response as LMR. The same framework applied to the transverse resistivity (Appendix B) likewise reproduces the experimentally observed angular dependence, further supporting the strain-based description of LMR.

Finally, we develop a microscopic picture of LMR based on the interplay among lattice strain, spin-orbit coupling, and spin-exchange field. Experimentally, LMR emerges only for magnetization rotations in the $zx$ and $yz$ planes, indicating that the out-of-plane component of the magnetization plays a central role. We define the LMR amplitude as the change in longitudinal resistivity $\rho_{xx}$ upon rotating the magnetization $\vec{m}$ from in plane ($m_z=0$) to out of plane ($m_z=1$):
\begin{align} \label{fvafvffa}
\rho_{\varepsilon}
=\frac{1}{2}\left(\left.\rho_{xx}\right\vert_{m_z=1}-\left.\rho_{xx}\right\vert_{m_z=0}\right),
\end{align}
with $\rho_{xx}=\frac{\sigma_{xx}}{\sigma_{xx}^2+\sigma_{xy}^2}$, where $\sigma_{xx}$ and $\sigma_{xy}$ denote the longitudinal and Hall conductivities, respectively. We decompose the longitudinal conductivity as $\sigma_{xx}=\sigma_{xx}^{\text{dia}}+\sigma_{xx}^{\text{off}}$, where $\sigma_{xx}^{\text{dia}}$ is the conventional Drude contribution and $\sigma_{xx}^{\text{off}}$ is an interband-coherence correction arising from impurity-induced quantum decoherence~\cite{zhang2026magnetoresistance,zhang2026quantum}. The latter is enabled by the off-diagonal Berry connection generated through the interplay between strain-induced Rashba spin-orbit coupling and the spin-exchange field (Supplemental Note S7~\cite{SM}).

In the dilute-impurity regime, $\sigma_{xx}^{\text{dia}}\gg\sigma_{xx}^{\text{off}}$ (with $\sigma_{xx}^{\text{dia}}\propto 1/n_i$ and $\sigma_{xx}^{\text{off}}\propto n_i$, where $n_i$ is the impurity density), while $\sigma_{xy}\ll\sigma_{xx}$. Taking $\sigma_{xx}^{\text{dia}}$ to be approximately independent of the magnetization direction, Eq.~\eqref{fvafvffa} reduces to
\begin{align}
\rho_{\varepsilon}\simeq\frac{\rho_D^2}{2}\left(\left.\sigma^{\text{off}}_{xx}\right\vert_{m_z=1}-\left.\sigma^{\text{off}}_{xx}\right\vert_{m_z=0}\right),
\end{align}
with $\rho_D=1/\sigma_{xx}^{\text{dia}}$.
The interband Berry connection enables impurity scattering to convert interband quantum coherence into a finite longitudinal conductivity correction $\sigma_{xx}^{\text{off}}$ through quantum decoherence \cite{zhang2026theory}. For a purely in-plane exchange field ($m_z=0$), the interband Berry connection is equivalent, up to a momentum shift, to that in the absence of exchange splitting, leaving $\sigma_{xx}^{\text{off}}$ essentially unchanged. By contrast, an out-of-plane exchange component ($m_z\neq0$) modifies the interband Berry connection and hence the decoherence-induced longitudinal response. Consequently, only the out-of-plane component of the exchange field produces an additional longitudinal resistivity, naturally accounting for the experimentally observed LMR in the $zx$ and $yz$ rotations and its absence in the $xy$ rotation.

The sign of $\rho_{\varepsilon}$ is determined by the corresponding change in $\sigma_{xx}^{\text{off}}$, allowing the same microscopic mechanism to produce either positive or negative LMR. This accounts for the opposite signs observed in Fe$_{85}$Mn$_{15}$ ($\rho_{\varepsilon}>0$) and Fe$_{50}$Co$_{50}$  ($\rho_{\varepsilon}<0$). Quantitatively, we estimate $\rho_D\simeq640~\mu\Omega\cdot\mathrm{cm}$ for Fe$_{85}$Mn$_{15}$  and $400~\mu\Omega\cdot\mathrm{cm}$ for Fe$_{50}$Co$_{50}$, corresponding to $\sigma_{xx}^{\text{dia}}\simeq40.3\ e^2/h$ and $64.5\ e^2/h$, respectively. Using the experimental ratios $\rho_{\varepsilon}/\rho_D\simeq+1.0\times10^{-3}$ for Fe$_{85}$Mn$_{15}$ and $-3.0\times10^{-3}$ for Fe$_{50}$Co$_{50}$, we obtain $\sigma_{xx}^{\text{off}}\simeq+0.1\ e^2/h$ and $-0.4\ e^2/h$, respectively, consistent with the numerical calculations in Supplementary Fig.~S8 \cite{SM}. This quantitative agreement supports impurity-induced decoherence of strain-generated Rashba spin–orbit coupling as the microscopic origin of LMR.

In summary, we report a previously unexpected LMR in ferromagnetic films, characterized by $\rho_{xx}(\beta)=\rho_{xx}(\gamma)$ and $\rho_{xx}(\alpha)=0$. The LMR magnitude closely tracks the out-of-plane lattice strain and vanishes upon strain relaxation. Extended vector-order theory attributes this distinctive symmetry to the coupling between the magnetization and lattice strain. Microscopically, LMR arises from impurity-induced decoherence of strain-generated Rashba spin–orbit coupling, with only the out-of-plane exchange component contributing to the longitudinal response. These results establish lattice strain as a non-magnetic degree of freedom for magnetoresistive transport and reveal decohering quantum geometry as a pathway linking lattice deformation, magnetism, and charge transport.

\textit{Acknowledgments---}X.P.Z. is supported by National Key R$\&$D Program of China (Grant Nos. 2025YFA1411200), the National Natural Science Foundation of China (Grant No. 12505012), and the Fundamental Research Funds for the Central Universities. W.X.F. is supported by the National Natural Science Foundation of China (Grants W2511003 and 12274027), the National Key R\&D Program of China (Grants 2022YFA1402600 and 2022YFA1403800). C.X.G is supported by the National Natural Science Foundation of China (Grant No. 12574122), and the Natural Science Foundation of Gansu Province (Grant No. 25JRRA638). Y.M. is supported by the National Natural Science Foundation of China (Grant No. 12504054), the Natural Science Foundation of Gansu Province (Grant Nos. 26JRRA1211 and 25JRRA988), and the Fundamental Research Funds for the Central Universities (No. lzujbky-2026-jdzx06 and No. lzummm202608).

\bibliography{Manuscript}

\begin{thebibliography}{42}%
\makeatletter
\providecommand \@ifxundefined [1]{%
 \@ifx{#1\undefined}
}%
\providecommand \@ifnum [1]{%
 \ifnum #1\expandafter \@firstoftwo
 \else \expandafter \@secondoftwo
 \fi
}%
\providecommand \@ifx [1]{%
 \ifx #1\expandafter \@firstoftwo
 \else \expandafter \@secondoftwo
 \fi
}%
\providecommand \natexlab [1]{#1}%
\providecommand \enquote  [1]{``#1''}%
\providecommand \bibnamefont  [1]{#1}%
\providecommand \bibfnamefont [1]{#1}%
\providecommand \citenamefont [1]{#1}%
\providecommand \href@noop [0]{\@secondoftwo}%
\providecommand \href [0]{\begingroup \@sanitize@url \@href}%
\providecommand \@href[1]{\@@startlink{#1}\@@href}%
\providecommand \@@href[1]{\endgroup#1\@@endlink}%
\providecommand \@sanitize@url [0]{\catcode `\\12\catcode `\$12\catcode `\&12\catcode `\#12\catcode `\^12\catcode `\_12\catcode `\%12\relax}%
\providecommand \@@startlink[1]{}%
\providecommand \@@endlink[0]{}%
\providecommand \url  [0]{\begingroup\@sanitize@url \@url }%
\providecommand \@url [1]{\endgroup\@href {#1}{\urlprefix }}%
\providecommand \urlprefix  [0]{URL }%
\providecommand \Eprint [0]{\href }%
\providecommand \doibase [0]{https://doi.org/}%
\providecommand \selectlanguage [0]{\@gobble}%
\providecommand \bibinfo  [0]{\@secondoftwo}%
\providecommand \bibfield  [0]{\@secondoftwo}%
\providecommand \translation [1]{[#1]}%
\providecommand \BibitemOpen [0]{}%
\providecommand \bibitemStop [0]{}%
\providecommand \bibitemNoStop [0]{.\EOS\space}%
\providecommand \EOS [0]{\spacefactor3000\relax}%
\providecommand \BibitemShut  [1]{\csname bibitem#1\endcsname}%
\let\auto@bib@innerbib\@empty
\bibitem [{\citenamefont {Thomson}(1857)}]{Thomson_1857}%
  \BibitemOpen
  \bibfield  {author} {\bibinfo {author} {\bibfnamefont {W.}~\bibnamefont {Thomson}},\ }\bibfield  {title} {\bibinfo {title} {On the electro-dynamic qualities of metals:—effects of magnetization on the electric conductivity of nickel and of iron},\ }\href {https://doi.org/10.1098/rspl.1856.0144} {\bibfield  {journal} {\bibinfo  {journal} {Proc. R. Soc.}\ }\textbf {\bibinfo {volume} {8}},\ \bibinfo {pages} {546} (\bibinfo {year} {1857})}\BibitemShut {NoStop}%
\bibitem [{\citenamefont {Smit}(1951)}]{Smit1951}%
  \BibitemOpen
  \bibfield  {author} {\bibinfo {author} {\bibfnamefont {J.}~\bibnamefont {Smit}},\ }\bibfield  {title} {\bibinfo {title} {Magnetoresistance of ferromagnetic metals and alloys at low temperatures},\ }\href {https://doi.org/10.1016/0031-8914(51)90117-6} {\bibfield  {journal} {\bibinfo  {journal} {Physica}\ }\textbf {\bibinfo {volume} {17}},\ \bibinfo {pages} {612} (\bibinfo {year} {1951})}\BibitemShut {NoStop}%
\bibitem [{\citenamefont {McGuire}\ and\ \citenamefont {Potter}(1975)}]{McGuirePotter1975}%
  \BibitemOpen
  \bibfield  {author} {\bibinfo {author} {\bibfnamefont {T.}~\bibnamefont {McGuire}}\ and\ \bibinfo {author} {\bibfnamefont {R.}~\bibnamefont {Potter}},\ }\bibfield  {title} {\bibinfo {title} {Anisotropic magnetoresistance in ferromagnetic 3d alloys},\ }\href {https://doi.org/10.1109/TMAG.1975.1058782} {\bibfield  {journal} {\bibinfo  {journal} {IEEE \ Trans.\ Magn.}\ }\textbf {\bibinfo {volume} {11}},\ \bibinfo {pages} {1018} (\bibinfo {year} {1975})}\BibitemShut {NoStop}%
\bibitem [{\citenamefont {Baibich}\ \emph {et~al.}(1988)\citenamefont {Baibich}, \citenamefont {Broto}, \citenamefont {Fert}, \citenamefont {Van~Dau}, \citenamefont {Petroff}, \citenamefont {Etienne}, \citenamefont {Creuzet}, \citenamefont {Friederich},\ and\ \citenamefont {Chazelas}}]{Baibich1988}%
  \BibitemOpen
  \bibfield  {author} {\bibinfo {author} {\bibfnamefont {M.~N.}\ \bibnamefont {Baibich}}, \bibinfo {author} {\bibfnamefont {J.~M.}\ \bibnamefont {Broto}}, \bibinfo {author} {\bibfnamefont {A.}~\bibnamefont {Fert}}, \bibinfo {author} {\bibfnamefont {F.~N.}\ \bibnamefont {Van~Dau}}, \bibinfo {author} {\bibfnamefont {F.}~\bibnamefont {Petroff}}, \bibinfo {author} {\bibfnamefont {P.}~\bibnamefont {Etienne}}, \bibinfo {author} {\bibfnamefont {G.}~\bibnamefont {Creuzet}}, \bibinfo {author} {\bibfnamefont {A.}~\bibnamefont {Friederich}},\ and\ \bibinfo {author} {\bibfnamefont {J.}~\bibnamefont {Chazelas}},\ }\bibfield  {title} {\bibinfo {title} {Giant magnetoresistance of (001)fe/(001)cr magnetic superlattices},\ }\href {https://doi.org/10.1103/PhysRevLett.61.2472} {\bibfield  {journal} {\bibinfo  {journal} {Phys. Rev. Lett.}\ }\textbf {\bibinfo {volume} {61}},\ \bibinfo {pages} {2472} (\bibinfo {year} {1988})}\BibitemShut {NoStop}%
\bibitem [{\citenamefont {Binasch}\ \emph {et~al.}(1989)\citenamefont {Binasch}, \citenamefont {Gr\"unberg}, \citenamefont {Saurenbach},\ and\ \citenamefont {Zinn}}]{Binasch1989}%
  \BibitemOpen
  \bibfield  {author} {\bibinfo {author} {\bibfnamefont {G.}~\bibnamefont {Binasch}}, \bibinfo {author} {\bibfnamefont {P.}~\bibnamefont {Gr\"unberg}}, \bibinfo {author} {\bibfnamefont {F.}~\bibnamefont {Saurenbach}},\ and\ \bibinfo {author} {\bibfnamefont {W.}~\bibnamefont {Zinn}},\ }\bibfield  {title} {\bibinfo {title} {Enhanced magnetoresistance in layered magnetic structures with antiferromagnetic interlayer exchange},\ }\href {https://doi.org/10.1103/PhysRevB.39.4828} {\bibfield  {journal} {\bibinfo  {journal} {Phys. Rev. B}\ }\textbf {\bibinfo {volume} {39}},\ \bibinfo {pages} {4828} (\bibinfo {year} {1989})}\BibitemShut {NoStop}%
\bibitem [{\citenamefont {Julliere}(1975)}]{Julliere1975}%
  \BibitemOpen
  \bibfield  {author} {\bibinfo {author} {\bibfnamefont {M.}~\bibnamefont {Julliere}},\ }\bibfield  {title} {\bibinfo {title} {Tunneling between ferromagnetic films},\ }\href {https://doi.org/10.1016/0375-9601(75)90174-7} {\bibfield  {journal} {\bibinfo  {journal} {Phys. Lett. A}\ }\textbf {\bibinfo {volume} {54}},\ \bibinfo {pages} {225} (\bibinfo {year} {1975})}\BibitemShut {NoStop}%
\bibitem [{\citenamefont {Moodera}\ \emph {et~al.}(1995)\citenamefont {Moodera}, \citenamefont {Kinder}, \citenamefont {Wong},\ and\ \citenamefont {Meservey}}]{Moodera1995}%
  \BibitemOpen
  \bibfield  {author} {\bibinfo {author} {\bibfnamefont {J.~S.}\ \bibnamefont {Moodera}}, \bibinfo {author} {\bibfnamefont {L.~R.}\ \bibnamefont {Kinder}}, \bibinfo {author} {\bibfnamefont {T.~M.}\ \bibnamefont {Wong}},\ and\ \bibinfo {author} {\bibfnamefont {R.}~\bibnamefont {Meservey}},\ }\bibfield  {title} {\bibinfo {title} {Large magnetoresistance at room temperature in ferromagnetic thin film tunnel junctions},\ }\href {https://doi.org/10.1103/PhysRevLett.74.3273} {\bibfield  {journal} {\bibinfo  {journal} {Phys. Rev. Lett.}\ }\textbf {\bibinfo {volume} {74}},\ \bibinfo {pages} {3273} (\bibinfo {year} {1995})}\BibitemShut {NoStop}%
\bibitem [{\citenamefont {Miyazaki}\ and\ \citenamefont {Tezuka}(1995)}]{MiyazakiTezuka1995}%
  \BibitemOpen
  \bibfield  {author} {\bibinfo {author} {\bibfnamefont {T.}~\bibnamefont {Miyazaki}}\ and\ \bibinfo {author} {\bibfnamefont {N.}~\bibnamefont {Tezuka}},\ }\bibfield  {title} {\bibinfo {title} {Giant magnetic tunneling effect in fe/al2o3/fe junction},\ }\href {https://doi.org/10.1016/0304-8853(95)90001-2} {\bibfield  {journal} {\bibinfo  {journal} {J. Magn. Magn. Mater.}\ }\textbf {\bibinfo {volume} {139}},\ \bibinfo {pages} {L231} (\bibinfo {year} {1995})}\BibitemShut {NoStop}%
\bibitem [{\citenamefont {Chen}\ \emph {et~al.}(2013)\citenamefont {Chen}, \citenamefont {Takahashi}, \citenamefont {Nakayama}, \citenamefont {Althammer}, \citenamefont {Goennenwein}, \citenamefont {Saitoh},\ and\ \citenamefont {Bauer}}]{chen2013theory}%
  \BibitemOpen
  \bibfield  {author} {\bibinfo {author} {\bibfnamefont {Y.-T.}\ \bibnamefont {Chen}}, \bibinfo {author} {\bibfnamefont {S.}~\bibnamefont {Takahashi}}, \bibinfo {author} {\bibfnamefont {H.}~\bibnamefont {Nakayama}}, \bibinfo {author} {\bibfnamefont {M.}~\bibnamefont {Althammer}}, \bibinfo {author} {\bibfnamefont {S.~T.~B.}\ \bibnamefont {Goennenwein}}, \bibinfo {author} {\bibfnamefont {E.}~\bibnamefont {Saitoh}},\ and\ \bibinfo {author} {\bibfnamefont {G.~E.~W.}\ \bibnamefont {Bauer}},\ }\bibfield  {title} {\bibinfo {title} {Theory of spin \text{Hall} magnetoresistance},\ }\href {https://doi.org/10.1103/PhysRevB.87.144411} {\bibfield  {journal} {\bibinfo  {journal} {Phys. Rev. B}\ }\textbf {\bibinfo {volume} {87}},\ \bibinfo {pages} {144411} (\bibinfo {year} {2013})}\BibitemShut {NoStop}%
\bibitem [{\citenamefont {Zhang}\ \emph {et~al.}(2019)\citenamefont {Zhang}, \citenamefont {Bergeret},\ and\ \citenamefont {Golovach}}]{zhang2019theory}%
  \BibitemOpen
  \bibfield  {author} {\bibinfo {author} {\bibfnamefont {X.-P.}\ \bibnamefont {Zhang}}, \bibinfo {author} {\bibfnamefont {F.~S.}\ \bibnamefont {Bergeret}},\ and\ \bibinfo {author} {\bibfnamefont {V.~N.}\ \bibnamefont {Golovach}},\ }\bibfield  {title} {\bibinfo {title} {Theory of spin \text{Hall} magnetoresistance from a microscopic perspective},\ }\href {https://doi.org/https://doi.org/10.1021/acs.nanolett.9b02459} {\bibfield  {journal} {\bibinfo  {journal} {Nano Lett.}\ }\textbf {\bibinfo {volume} {19}},\ \bibinfo {pages} {6330} (\bibinfo {year} {2019})}\BibitemShut {NoStop}%
\bibitem [{\citenamefont {Nakayama}\ \emph {et~al.}(2013)\citenamefont {Nakayama}, \citenamefont {Althammer}, \citenamefont {Chen}, \citenamefont {Uchida}, \citenamefont {Kajiwara}, \citenamefont {Kikuchi}, \citenamefont {Ohtani}, \citenamefont {Gepr\"ags},\ and\ \citenamefont {et~al.}}]{nakayama2013spin}%
  \BibitemOpen
  \bibfield  {author} {\bibinfo {author} {\bibfnamefont {H.}~\bibnamefont {Nakayama}}, \bibinfo {author} {\bibfnamefont {M.}~\bibnamefont {Althammer}}, \bibinfo {author} {\bibfnamefont {Y.-T.}\ \bibnamefont {Chen}}, \bibinfo {author} {\bibfnamefont {K.}~\bibnamefont {Uchida}}, \bibinfo {author} {\bibfnamefont {Y.}~\bibnamefont {Kajiwara}}, \bibinfo {author} {\bibfnamefont {D.}~\bibnamefont {Kikuchi}}, \bibinfo {author} {\bibfnamefont {T.}~\bibnamefont {Ohtani}}, \bibinfo {author} {\bibfnamefont {S.}~\bibnamefont {Gepr\"ags}},\ and\ \bibinfo {author} {\bibnamefont {et~al.}},\ }\bibfield  {title} {\bibinfo {title} {Spin {Hall} magnetoresistance induced by a nonequilibrium proximity effect},\ }\href {https://doi.org/10.1103/PhysRevLett.110.206601} {\bibfield  {journal} {\bibinfo  {journal} {Phys. Rev. Lett.}\ }\textbf {\bibinfo {volume} {110}},\ \bibinfo {pages} {206601} (\bibinfo {year} {2013})}\BibitemShut {NoStop}%
\bibitem [{\citenamefont {Miao}\ \emph {et~al.}(2014)\citenamefont {Miao}, \citenamefont {Huang}, \citenamefont {Qu},\ and\ \citenamefont {Chien}}]{PhysRevLett.112.236601}%
  \BibitemOpen
  \bibfield  {author} {\bibinfo {author} {\bibfnamefont {B.~F.}\ \bibnamefont {Miao}}, \bibinfo {author} {\bibfnamefont {S.~Y.}\ \bibnamefont {Huang}}, \bibinfo {author} {\bibfnamefont {D.}~\bibnamefont {Qu}},\ and\ \bibinfo {author} {\bibfnamefont {C.~L.}\ \bibnamefont {Chien}},\ }\bibfield  {title} {\bibinfo {title} {Physical origins of the new magnetoresistance in $\mathrm{Pt}/\mathrm{YIG}$},\ }\href {https://doi.org/10.1103/PhysRevLett.112.236601} {\bibfield  {journal} {\bibinfo  {journal} {Phys. Rev. Lett.}\ }\textbf {\bibinfo {volume} {112}},\ \bibinfo {pages} {236601} (\bibinfo {year} {2014})}\BibitemShut {NoStop}%
\bibitem [{\citenamefont {Kim}\ \emph {et~al.}(2016)\citenamefont {Kim}, \citenamefont {Sheng}, \citenamefont {Takahashi}, \citenamefont {Mitani},\ and\ \citenamefont {Hayashi}}]{kim2016spin}%
  \BibitemOpen
  \bibfield  {author} {\bibinfo {author} {\bibfnamefont {J.}~\bibnamefont {Kim}}, \bibinfo {author} {\bibfnamefont {P.}~\bibnamefont {Sheng}}, \bibinfo {author} {\bibfnamefont {S.}~\bibnamefont {Takahashi}}, \bibinfo {author} {\bibfnamefont {S.}~\bibnamefont {Mitani}},\ and\ \bibinfo {author} {\bibfnamefont {M.}~\bibnamefont {Hayashi}},\ }\bibfield  {title} {\bibinfo {title} {Spin {Hall} magnetoresistance in metallic bilayers},\ }\href {https://doi.org/10.1103/PhysRevLett.116.097201} {\bibfield  {journal} {\bibinfo  {journal} {Phys. Rev. Lett.}\ }\textbf {\bibinfo {volume} {116}},\ \bibinfo {pages} {097201} (\bibinfo {year} {2016})}\BibitemShut {NoStop}%
\bibitem [{\citenamefont {Nakayama}\ \emph {et~al.}(2016)\citenamefont {Nakayama}, \citenamefont {Kanno}, \citenamefont {An}, \citenamefont {Tashiro}, \citenamefont {Haku}, \citenamefont {Nomura},\ and\ \citenamefont {Ando}}]{nakayama2016rashba}%
  \BibitemOpen
  \bibfield  {author} {\bibinfo {author} {\bibfnamefont {H.}~\bibnamefont {Nakayama}}, \bibinfo {author} {\bibfnamefont {Y.}~\bibnamefont {Kanno}}, \bibinfo {author} {\bibfnamefont {H.}~\bibnamefont {An}}, \bibinfo {author} {\bibfnamefont {T.}~\bibnamefont {Tashiro}}, \bibinfo {author} {\bibfnamefont {S.}~\bibnamefont {Haku}}, \bibinfo {author} {\bibfnamefont {A.}~\bibnamefont {Nomura}},\ and\ \bibinfo {author} {\bibfnamefont {K.}~\bibnamefont {Ando}},\ }\bibfield  {title} {\bibinfo {title} {{Rashba-Edelstein magnetoresistance in metallic heterostructures}},\ }\href {https://doi.org/10.1103/PhysRevLett.117.116602} {\bibfield  {journal} {\bibinfo  {journal} {Phys. Rev. Lett.}\ }\textbf {\bibinfo {volume} {117}},\ \bibinfo {pages} {116602} (\bibinfo {year} {2016})}\BibitemShut {NoStop}%
\bibitem [{\citenamefont {Zhou}\ \emph {et~al.}(2018)\citenamefont {Zhou}, \citenamefont {Song}, \citenamefont {Liu}, \citenamefont {Luan}, \citenamefont {Wang}, \citenamefont {Sun}, \citenamefont {Jiang}, \citenamefont {Xiang}, \citenamefont {Chen}, \citenamefont {Du}, \citenamefont {Ding}, \citenamefont {Xia}, \citenamefont {Xiao},\ and\ \citenamefont {Wu}}]{Zhou_2018}%
  \BibitemOpen
  \bibfield  {author} {\bibinfo {author} {\bibfnamefont {L.}~\bibnamefont {Zhou}}, \bibinfo {author} {\bibfnamefont {H.}~\bibnamefont {Song}}, \bibinfo {author} {\bibfnamefont {K.}~\bibnamefont {Liu}}, \bibinfo {author} {\bibfnamefont {Z.}~\bibnamefont {Luan}}, \bibinfo {author} {\bibfnamefont {P.}~\bibnamefont {Wang}}, \bibinfo {author} {\bibfnamefont {L.}~\bibnamefont {Sun}}, \bibinfo {author} {\bibfnamefont {S.}~\bibnamefont {Jiang}}, \bibinfo {author} {\bibfnamefont {H.}~\bibnamefont {Xiang}}, \bibinfo {author} {\bibfnamefont {Y.}~\bibnamefont {Chen}}, \bibinfo {author} {\bibfnamefont {J.}~\bibnamefont {Du}}, \bibinfo {author} {\bibfnamefont {H.}~\bibnamefont {Ding}}, \bibinfo {author} {\bibfnamefont {K.}~\bibnamefont {Xia}}, \bibinfo {author} {\bibfnamefont {J.}~\bibnamefont {Xiao}},\ and\ \bibinfo {author} {\bibfnamefont {D.}~\bibnamefont {Wu}},\ }\bibfield  {title} {\bibinfo {title} {Observation of spin-orbit magnetoresistance in metallic thin films on magnetic insulators},\ }\href
  {https://doi.org/10.1126/sciadv.aao3318} {\bibfield  {journal} {\bibinfo  {journal} {Sci. Adv.}\ }\textbf {\bibinfo {volume} {4}},\ \bibinfo {pages} {eaao3318} (\bibinfo {year} {2018})}\BibitemShut {NoStop}%
\bibitem [{\citenamefont {Yang}\ \emph {et~al.}(2018)\citenamefont {Yang}, \citenamefont {Luo}, \citenamefont {Wu}, \citenamefont {Xu}, \citenamefont {Li}, \citenamefont {Pennycook}, \citenamefont {Zhang},\ and\ \citenamefont {Wu}}]{yang2018anomalous}%
  \BibitemOpen
  \bibfield  {author} {\bibinfo {author} {\bibfnamefont {Y.}~\bibnamefont {Yang}}, \bibinfo {author} {\bibfnamefont {Z.}~\bibnamefont {Luo}}, \bibinfo {author} {\bibfnamefont {H.}~\bibnamefont {Wu}}, \bibinfo {author} {\bibfnamefont {Y.}~\bibnamefont {Xu}}, \bibinfo {author} {\bibfnamefont {R.-W.}\ \bibnamefont {Li}}, \bibinfo {author} {\bibfnamefont {S.~J.}\ \bibnamefont {Pennycook}}, \bibinfo {author} {\bibfnamefont {S.}~\bibnamefont {Zhang}},\ and\ \bibinfo {author} {\bibfnamefont {Y.}~\bibnamefont {Wu}},\ }\bibfield  {title} {\bibinfo {title} {Anomalous {Hall} magnetoresistance in a ferromagnet},\ }\href {https://doi.org/10.1038/s41467-018-04712-9} {\bibfield  {journal} {\bibinfo  {journal} {Nat. Commun.}\ }\textbf {\bibinfo {volume} {9}},\ \bibinfo {pages} {2255} (\bibinfo {year} {2018})}\BibitemShut {NoStop}%
\bibitem [{\citenamefont {Ding}\ \emph {et~al.}(2022)\citenamefont {Ding}, \citenamefont {Liang}, \citenamefont {Go}, \citenamefont {Yun}, \citenamefont {Xue}, \citenamefont {Liu}, \citenamefont {Becker}, \citenamefont {Yang}, \citenamefont {Du},\ and\ \citenamefont {Wang~et al.}}]{ding2022observation}%
  \BibitemOpen
  \bibfield  {author} {\bibinfo {author} {\bibfnamefont {S.}~\bibnamefont {Ding}}, \bibinfo {author} {\bibfnamefont {Z.}~\bibnamefont {Liang}}, \bibinfo {author} {\bibfnamefont {D.}~\bibnamefont {Go}}, \bibinfo {author} {\bibfnamefont {C.}~\bibnamefont {Yun}}, \bibinfo {author} {\bibfnamefont {M.}~\bibnamefont {Xue}}, \bibinfo {author} {\bibfnamefont {Z.}~\bibnamefont {Liu}}, \bibinfo {author} {\bibfnamefont {S.}~\bibnamefont {Becker}}, \bibinfo {author} {\bibfnamefont {W.}~\bibnamefont {Yang}}, \bibinfo {author} {\bibfnamefont {H.}~\bibnamefont {Du}},\ and\ \bibinfo {author} {\bibfnamefont {C.}~\bibnamefont {Wang~et al.}},\ }\bibfield  {title} {\bibinfo {title} {{Observation of the orbital Rashba-Edelstein magnetoresistance}},\ }\href {https://doi.org/10.1103/PhysRevLett.128.067201} {\bibfield  {journal} {\bibinfo  {journal} {Phys. Rev. Lett.}\ }\textbf {\bibinfo {volume} {128}},\ \bibinfo {pages} {067201} (\bibinfo {year} {2022})}\BibitemShut {NoStop}%
\bibitem [{\citenamefont {V\'elez}\ \emph {et~al.}(2016)\citenamefont {V\'elez}, \citenamefont {Golovach}, \citenamefont {Bedoya-Pinto}, \citenamefont {Isasa}, \citenamefont {Sagasta}, \citenamefont {Abadia}, \citenamefont {Rogero}, \citenamefont {Hueso}, \citenamefont {Bergeret},\ and\ \citenamefont {Casanova}}]{golovach2013hanle}%
  \BibitemOpen
  \bibfield  {author} {\bibinfo {author} {\bibfnamefont {S.}~\bibnamefont {V\'elez}}, \bibinfo {author} {\bibfnamefont {V.~N.}\ \bibnamefont {Golovach}}, \bibinfo {author} {\bibfnamefont {A.}~\bibnamefont {Bedoya-Pinto}}, \bibinfo {author} {\bibfnamefont {M.}~\bibnamefont {Isasa}}, \bibinfo {author} {\bibfnamefont {E.}~\bibnamefont {Sagasta}}, \bibinfo {author} {\bibfnamefont {M.}~\bibnamefont {Abadia}}, \bibinfo {author} {\bibfnamefont {C.}~\bibnamefont {Rogero}}, \bibinfo {author} {\bibfnamefont {L.~E.}\ \bibnamefont {Hueso}}, \bibinfo {author} {\bibfnamefont {F.~S.}\ \bibnamefont {Bergeret}},\ and\ \bibinfo {author} {\bibfnamefont {F.}~\bibnamefont {Casanova}},\ }\bibfield  {title} {\bibinfo {title} {Hanle magnetoresistance in thin metal films with strong spin-orbit coupling},\ }\href {https://doi.org/10.1103/PhysRevLett.116.016603} {\bibfield  {journal} {\bibinfo  {journal} {Phys. Rev. Lett.}\ }\textbf {\bibinfo {volume} {116}},\ \bibinfo {pages} {016603} (\bibinfo {year} {2016})}\BibitemShut {NoStop}%
\bibitem [{\citenamefont {Wu}\ \emph {et~al.}(2016)\citenamefont {Wu}, \citenamefont {Zhang}, \citenamefont {Wan}, \citenamefont {Tao}, \citenamefont {Huang}, \citenamefont {Kong},\ and\ \citenamefont {Han}}]{wu2016hanle}%
  \BibitemOpen
  \bibfield  {author} {\bibinfo {author} {\bibfnamefont {H.}~\bibnamefont {Wu}}, \bibinfo {author} {\bibfnamefont {X.}~\bibnamefont {Zhang}}, \bibinfo {author} {\bibfnamefont {C.~H.}\ \bibnamefont {Wan}}, \bibinfo {author} {\bibfnamefont {B.~S.}\ \bibnamefont {Tao}}, \bibinfo {author} {\bibfnamefont {L.}~\bibnamefont {Huang}}, \bibinfo {author} {\bibfnamefont {W.~J.}\ \bibnamefont {Kong}},\ and\ \bibinfo {author} {\bibfnamefont {X.~F.}\ \bibnamefont {Han}},\ }\bibfield  {title} {\bibinfo {title} {Hanle magnetoresistance: {The} role of edge spin accumulation and interfacial spin current},\ }\href {https://doi.org/10.1103/PhysRevB.94.174407} {\bibfield  {journal} {\bibinfo  {journal} {Phys. Rev. B}\ }\textbf {\bibinfo {volume} {94}},\ \bibinfo {pages} {174407} (\bibinfo {year} {2016})}\BibitemShut {NoStop}%
\bibitem [{\citenamefont {Sala}\ \emph {et~al.}(2023)\citenamefont {Sala}, \citenamefont {Wang}, \citenamefont {Legrand},\ and\ \citenamefont {Gambardella}}]{sala2023orbital}%
  \BibitemOpen
  \bibfield  {author} {\bibinfo {author} {\bibfnamefont {G.}~\bibnamefont {Sala}}, \bibinfo {author} {\bibfnamefont {H.}~\bibnamefont {Wang}}, \bibinfo {author} {\bibfnamefont {W.}~\bibnamefont {Legrand}},\ and\ \bibinfo {author} {\bibfnamefont {P.}~\bibnamefont {Gambardella}},\ }\bibfield  {title} {\bibinfo {title} {{Orbital {Hanle} magnetoresistance in a 3d transition metal}},\ }\href {https://doi.org/10.1103/PhysRevLett.131.156703} {\bibfield  {journal} {\bibinfo  {journal} {Phys. Rev. Lett.}\ }\textbf {\bibinfo {volume} {131}},\ \bibinfo {pages} {156703} (\bibinfo {year} {2023})}\BibitemShut {NoStop}%
\bibitem [{\citenamefont {Wang}\ \emph {et~al.}(2023{\natexlab{a}})\citenamefont {Wang}, \citenamefont {Chen}, \citenamefont {Wang}, \citenamefont {Lian}, \citenamefont {Liu}, \citenamefont {Li}, \citenamefont {Miao},\ and\ \citenamefont {Gao}}]{Wang_2023}%
  \BibitemOpen
  \bibfield  {author} {\bibinfo {author} {\bibfnamefont {P.~J.}\ \bibnamefont {Wang}}, \bibinfo {author} {\bibfnamefont {P.}~\bibnamefont {Chen}}, \bibinfo {author} {\bibfnamefont {Y.~Z.}\ \bibnamefont {Wang}}, \bibinfo {author} {\bibfnamefont {Z.~Y.}\ \bibnamefont {Lian}}, \bibinfo {author} {\bibfnamefont {P.}~\bibnamefont {Liu}}, \bibinfo {author} {\bibfnamefont {X.~L.}\ \bibnamefont {Li}}, \bibinfo {author} {\bibfnamefont {Y.}~\bibnamefont {Miao}},\ and\ \bibinfo {author} {\bibfnamefont {C.~X.}\ \bibnamefont {Gao}},\ }\bibfield  {title} {\bibinfo {title} {Sign change of competing contributions to the side jump by impurity, phonon, and magnon scattering},\ }\href {https://doi.org/10.1103/PhysRevB.107.094418} {\bibfield  {journal} {\bibinfo  {journal} {Phys. Rev. B}\ }\textbf {\bibinfo {volume} {107}},\ \bibinfo {pages} {094418} (\bibinfo {year} {2023}{\natexlab{a}})}\BibitemShut {NoStop}%
\bibitem [{\citenamefont {Miao}\ \emph {et~al.}(2024)\citenamefont {Miao}, \citenamefont {Sun}, \citenamefont {Gao}, \citenamefont {Xue},\ and\ \citenamefont {Wang}}]{miao2024anisotropic}%
  \BibitemOpen
  \bibfield  {author} {\bibinfo {author} {\bibfnamefont {Y.}~\bibnamefont {Miao}}, \bibinfo {author} {\bibfnamefont {J.}~\bibnamefont {Sun}}, \bibinfo {author} {\bibfnamefont {C.}~\bibnamefont {Gao}}, \bibinfo {author} {\bibfnamefont {D.}~\bibnamefont {Xue}},\ and\ \bibinfo {author} {\bibfnamefont {X.~R.}\ \bibnamefont {Wang}},\ }\bibfield  {title} {\bibinfo {title} {{Anisotropic galvanomagnetic effects in single cubic crystals: {A} theory and its verification}},\ }\href {https://doi.org/10.1103/PhysRevLett.132.206701} {\bibfield  {journal} {\bibinfo  {journal} {Phys. Rev. Lett.}\ }\textbf {\bibinfo {volume} {132}},\ \bibinfo {pages} {206701} (\bibinfo {year} {2024})}\BibitemShut {NoStop}%
\bibitem [{\citenamefont {Miao}\ \emph {et~al.}(2023)\citenamefont {Miao}, \citenamefont {Li}, \citenamefont {Chen}, \citenamefont {Gao},\ and\ \citenamefont {Xue}}]{miao2023temperature}%
  \BibitemOpen
  \bibfield  {author} {\bibinfo {author} {\bibfnamefont {Y.}~\bibnamefont {Miao}}, \bibinfo {author} {\bibfnamefont {T.}~\bibnamefont {Li}}, \bibinfo {author} {\bibfnamefont {X.~R.}\ \bibnamefont {Chen}}, \bibinfo {author} {\bibfnamefont {C.~X.}\ \bibnamefont {Gao}},\ and\ \bibinfo {author} {\bibfnamefont {D.~S.}\ \bibnamefont {Xue}},\ }\bibfield  {title} {\bibinfo {title} {Temperature dependence of angular-dependent magnetoresistance in epitaxial {Fe(001)} film},\ }\href {https://doi.org/10.1063/5.0135410} {\bibfield  {journal} {\bibinfo  {journal} {J. Appl. Phys.}\ }\textbf {\bibinfo {volume} {133}},\ \bibinfo {pages} {103902} (\bibinfo {year} {2023})}\BibitemShut {NoStop}%
\bibitem [{\citenamefont {Zhu}\ \emph {et~al.}(2025)\citenamefont {Zhu}, \citenamefont {Liu},\ and\ \citenamefont {Wang}}]{Zhu_2025}%
  \BibitemOpen
  \bibfield  {author} {\bibinfo {author} {\bibfnamefont {L.~J.}\ \bibnamefont {Zhu}}, \bibinfo {author} {\bibfnamefont {Q.~B.}\ \bibnamefont {Liu}},\ and\ \bibinfo {author} {\bibfnamefont {X.~R.}\ \bibnamefont {Wang}},\ }\bibfield  {title} {\bibinfo {title} {Physics origin of universal unusual magnetoresistance},\ }\href {https://doi.org/10.1093/nsr/nwaf240} {\bibfield  {journal} {\bibinfo  {journal} {Natl. Sci. Rev.}\ }\textbf {\bibinfo {volume} {12}},\ \bibinfo {pages} {nwaf240} (\bibinfo {year} {2025})}\BibitemShut {NoStop}%
\bibitem [{\citenamefont {Wang}\ \emph {et~al.}(2023{\natexlab{b}})\citenamefont {Wang}, \citenamefont {Wang},\ and\ \citenamefont {Wang}}]{wang2023theory}%
  \BibitemOpen
  \bibfield  {author} {\bibinfo {author} {\bibfnamefont {X.~R.}\ \bibnamefont {Wang}}, \bibinfo {author} {\bibfnamefont {C.}~\bibnamefont {Wang}},\ and\ \bibinfo {author} {\bibfnamefont {X.~S.}\ \bibnamefont {Wang}},\ }\bibfield  {title} {\bibinfo {title} {A theory of unusual anisotropic magnetoresistance in bilayer heterostructures},\ }\href {https://doi.org/10.1038/s41598-023-27530-6} {\bibfield  {journal} {\bibinfo  {journal} {Sci. Rep.}\ }\textbf {\bibinfo {volume} {13}},\ \bibinfo {pages} {309} (\bibinfo {year} {2023}{\natexlab{b}})}\BibitemShut {NoStop}%
\bibitem [{\citenamefont {Chen}\ and\ \citenamefont {Marsocci}(1972)}]{Chen_1972}%
  \BibitemOpen
  \bibfield  {author} {\bibinfo {author} {\bibfnamefont {T.~T.}\ \bibnamefont {Chen}}\ and\ \bibinfo {author} {\bibfnamefont {V.~A.}\ \bibnamefont {Marsocci}},\ }\bibfield  {title} {\bibinfo {title} {Transverse magnetoresistivity anisotropy measurements and the geometrical size effect in nickel thin films},\ }\href {https://doi.org/10.1063/1.1661360} {\bibfield  {journal} {\bibinfo  {journal} {J. Appl. Phys.}\ }\textbf {\bibinfo {volume} {43}},\ \bibinfo {pages} {1554} (\bibinfo {year} {1972})}\BibitemShut {NoStop}%
\bibitem [{\citenamefont {Zou}\ \emph {et~al.}(2016)\citenamefont {Zou}, \citenamefont {Zhang}, \citenamefont {Gu}, \citenamefont {Cai},\ and\ \citenamefont {Sun}}]{PhysRevB.93.075309}%
  \BibitemOpen
  \bibfield  {author} {\bibinfo {author} {\bibfnamefont {L.~K.}\ \bibnamefont {Zou}}, \bibinfo {author} {\bibfnamefont {Y.}~\bibnamefont {Zhang}}, \bibinfo {author} {\bibfnamefont {L.}~\bibnamefont {Gu}}, \bibinfo {author} {\bibfnamefont {J.~W.}\ \bibnamefont {Cai}},\ and\ \bibinfo {author} {\bibfnamefont {L.}~\bibnamefont {Sun}},\ }\bibfield  {title} {\bibinfo {title} {Tunable angular-dependent magnetoresistance correlations in magnetic films and their implications for spin {Hall} magnetoresistance analysis},\ }\href {https://doi.org/10.1103/PhysRevB.93.075309} {\bibfield  {journal} {\bibinfo  {journal} {Phys. Rev. B}\ }\textbf {\bibinfo {volume} {93}},\ \bibinfo {pages} {075309} (\bibinfo {year} {2016})}\BibitemShut {NoStop}%
\bibitem [{\citenamefont {Mai}\ \emph {et~al.}(2026)\citenamefont {Mai}, \citenamefont {Wu}, \citenamefont {Chen}, \citenamefont {Huang}, \citenamefont {Fan},\ and\ \citenamefont {Qu}}]{Mai_2026}%
  \BibitemOpen
  \bibfield  {author} {\bibinfo {author} {\bibfnamefont {S.~C.}\ \bibnamefont {Mai}}, \bibinfo {author} {\bibfnamefont {P.~H.}\ \bibnamefont {Wu}}, \bibinfo {author} {\bibfnamefont {C.~W.}\ \bibnamefont {Chen}}, \bibinfo {author} {\bibfnamefont {S.~Y.}\ \bibnamefont {Huang}}, \bibinfo {author} {\bibfnamefont {X.}~\bibnamefont {Fan}},\ and\ \bibinfo {author} {\bibfnamefont {D.~R.}\ \bibnamefont {Qu}},\ }\bibfield  {title} {\bibinfo {title} {Observation of the magnon hall magnetoresistance effect},\ }\href {https://doi.org/10.1103/gkdb-1j21} {\bibfield  {journal} {\bibinfo  {journal} {Phys. Rev. Lett.}\ }\textbf {\bibinfo {volume} {136}},\ \bibinfo {pages} {116704} (\bibinfo {year} {2026})}\BibitemShut {NoStop}%
\bibitem [{SM()}]{SM}%
  \BibitemOpen
  \href@noop {} {\bibinfo  {journal} {See Supplemental Material at [{URL} will be inserted by the publisher] for details of the Hall-bar device structures, additional magnetoresistance measurements, determination of lattice constants, development of the order-vector theory for lattice-strain-induced magnetoresistance, and derivation of the quantum-decoherence-induced transport theory, which includes Refs.~\cite{Hsu2004Substrate,PhysRevB.68.224407,zhang2026magnetoresistance,zhang2026quantum,zhang2026theory,zhang2026theoryti}}\ }\BibitemShut {NoStop}%
\bibitem [{\citenamefont {Hsu}\ \emph {et~al.}(2004)\citenamefont {Hsu}, \citenamefont {Sun}, \citenamefont {Wang}, \citenamefont {Kuo}, \citenamefont {Hsieh},\ and\ \citenamefont {Liang}}]{Hsu2004Substrate}%
  \BibitemOpen
\bibfield  {journal} {  }\bibfield  {author} {\bibinfo {author} {\bibfnamefont {J.-H.}\ \bibnamefont {Hsu}}, \bibinfo {author} {\bibfnamefont {Y.-S.}\ \bibnamefont {Sun}}, \bibinfo {author} {\bibfnamefont {H.-X.}\ \bibnamefont {Wang}}, \bibinfo {author} {\bibfnamefont {P.~C.}\ \bibnamefont {Kuo}}, \bibinfo {author} {\bibfnamefont {T.-H.}\ \bibnamefont {Hsieh}},\ and\ \bibinfo {author} {\bibfnamefont {C.-T.}\ \bibnamefont {Liang}},\ }\bibfield  {title} {\bibinfo {title} {Substrate dependence of large ordinary magnetoresistance in sputtered {Bi} films},\ }\href {https://doi.org/10.1016/j.jmmm.2003.12.743} {\bibfield  {journal} {\bibinfo  {journal} {J. Magn. Magn. Mater.}\ }\textbf {\bibinfo {volume} {272-276}},\ \bibinfo {pages} {1769} (\bibinfo {year} {2004})}\BibitemShut {NoStop}%
\bibitem [{\citenamefont {Baldrati}\ \emph {et~al.}(2018)\citenamefont {Baldrati}, \citenamefont {Ross}, \citenamefont {Niizeki}, \citenamefont {Schneider}, \citenamefont {Ramos}, \citenamefont {Cramer}, \citenamefont {Gomonay}, \citenamefont {Filianina}, \citenamefont {Savchenko}, \citenamefont {Heinze}, \citenamefont {Kleibert}, \citenamefont {Saitoh}, \citenamefont {Sinova},\ and\ \citenamefont {Kl\"aui}}]{PhysRevB.98.024422}%
  \BibitemOpen
  \bibfield  {author} {\bibinfo {author} {\bibfnamefont {L.}~\bibnamefont {Baldrati}}, \bibinfo {author} {\bibfnamefont {A.}~\bibnamefont {Ross}}, \bibinfo {author} {\bibfnamefont {T.}~\bibnamefont {Niizeki}}, \bibinfo {author} {\bibfnamefont {C.}~\bibnamefont {Schneider}}, \bibinfo {author} {\bibfnamefont {R.}~\bibnamefont {Ramos}}, \bibinfo {author} {\bibfnamefont {J.}~\bibnamefont {Cramer}}, \bibinfo {author} {\bibfnamefont {O.}~\bibnamefont {Gomonay}}, \bibinfo {author} {\bibfnamefont {M.}~\bibnamefont {Filianina}}, \bibinfo {author} {\bibfnamefont {T.}~\bibnamefont {Savchenko}}, \bibinfo {author} {\bibfnamefont {D.}~\bibnamefont {Heinze}}, \bibinfo {author} {\bibfnamefont {A.}~\bibnamefont {Kleibert}}, \bibinfo {author} {\bibfnamefont {E.}~\bibnamefont {Saitoh}}, \bibinfo {author} {\bibfnamefont {J.}~\bibnamefont {Sinova}},\ and\ \bibinfo {author} {\bibfnamefont {M.}~\bibnamefont {Kl\"aui}},\ }\bibfield  {title} {\bibinfo {title} {Full angular dependence of the spin hall and ordinary magnetoresistance in
  epitaxial antiferromagnetic {NiO(001)/Pt} thin films},\ }\href {https://doi.org/10.1103/PhysRevB.98.024422} {\bibfield  {journal} {\bibinfo  {journal} {Phys. Rev. B}\ }\textbf {\bibinfo {volume} {98}},\ \bibinfo {pages} {024422} (\bibinfo {year} {2018})}\BibitemShut {NoStop}%
\bibitem [{\citenamefont {Jing}\ \emph {et~al.}(2003)\citenamefont {Jing}, \citenamefont {Cao},\ and\ \citenamefont {Zhang}}]{PhysRevB.68.224407}%
  \BibitemOpen
  \bibfield  {author} {\bibinfo {author} {\bibfnamefont {C.}~\bibnamefont {Jing}}, \bibinfo {author} {\bibfnamefont {S.~X.}\ \bibnamefont {Cao}},\ and\ \bibinfo {author} {\bibfnamefont {J.~C.}\ \bibnamefont {Zhang}},\ }\bibfield  {title} {\bibinfo {title} {Lattice constant dependence of magnetic properties in bcc and fcc {${\mathrm{Fe}}_{x}{\mathrm{Mn}}_{1\ensuremath{-}x}$} alloys},\ }\href {https://doi.org/10.1103/PhysRevB.68.224407} {\bibfield  {journal} {\bibinfo  {journal} {Phys. Rev. B}\ }\textbf {\bibinfo {volume} {68}},\ \bibinfo {pages} {224407} (\bibinfo {year} {2003})}\BibitemShut {NoStop}%
\bibitem [{\citenamefont {Zhang}\ \emph {et~al.}(2016)\citenamefont {Zhang}, \citenamefont {Wang},\ and\ \citenamefont {Zhang}}]{zhang2016new}%
  \BibitemOpen
  \bibfield  {author} {\bibinfo {author} {\bibfnamefont {Y.}~\bibnamefont {Zhang}}, \bibinfo {author} {\bibfnamefont {X.}~\bibnamefont {Wang}},\ and\ \bibinfo {author} {\bibfnamefont {H.}~\bibnamefont {Zhang}},\ }\bibfield  {title} {\bibinfo {title} {New galvanomagnetic effects of polycrystalline magnetic films},\ }\href {https://doi.org/10.1209/0295-5075/113/47003} {\bibfield  {journal} {\bibinfo  {journal} {Europhys. Lett.}\ }\textbf {\bibinfo {volume} {113}},\ \bibinfo {pages} {47003} (\bibinfo {year} {2016})}\BibitemShut {NoStop}%
\bibitem [{\citenamefont {Sakurai}\ and\ \citenamefont {Tuan}(1994)}]{Sakurai_Tuan_1994}%
  \BibitemOpen
  \bibfield  {author} {\bibinfo {author} {\bibfnamefont {J.~J.}\ \bibnamefont {Sakurai}}\ and\ \bibinfo {author} {\bibfnamefont {S.~F.}\ \bibnamefont {Tuan}},\ }\bibinfo {title} {{Modern Quantum Mechanics (Revised Edition) }}\ (\bibinfo  {publisher} {Addison Wesley Longman, Reading, MA},\ \bibinfo {year} {1994})\BibitemShut {NoStop}%
\bibitem [{\citenamefont {Zhang}\ \emph {et~al.}(2026{\natexlab{a}})\citenamefont {Zhang}, \citenamefont {Feng}, \citenamefont {Liu},\ and\ \citenamefont {Yao}}]{zhang2026magnetoresistance}%
  \BibitemOpen
  \bibfield  {author} {\bibinfo {author} {\bibfnamefont {X.-P.}\ \bibnamefont {Zhang}}, \bibinfo {author} {\bibfnamefont {Y.}~\bibnamefont {Feng}}, \bibinfo {author} {\bibfnamefont {H.}~\bibnamefont {Liu}},\ and\ \bibinfo {author} {\bibfnamefont {Y.}~\bibnamefont {Yao}},\ }\bibfield  {title} {\bibinfo {title} {Magnetoresistance from decoherence},\ }\href {http://arxiv.org/abs/2604.17672} {\bibfield  {journal} {\bibinfo  {journal} {arXiv preprint arXiv:2604.17672}\ } (\bibinfo {year} {2026}{\natexlab{a}})}\BibitemShut {NoStop}%
\bibitem [{\citenamefont {Zhang}\ \emph {et~al.}(2026{\natexlab{b}})\citenamefont {Zhang}, \citenamefont {Feng}, \citenamefont {Shao}, \citenamefont {Liu},\ and\ \citenamefont {Yao}}]{zhang2026quantum}%
  \BibitemOpen
  \bibfield  {author} {\bibinfo {author} {\bibfnamefont {X.~P.}\ \bibnamefont {Zhang}}, \bibinfo {author} {\bibfnamefont {Y.~Q.}\ \bibnamefont {Feng}}, \bibinfo {author} {\bibfnamefont {J.}~\bibnamefont {Shao}}, \bibinfo {author} {\bibfnamefont {H.}~\bibnamefont {Liu}},\ and\ \bibinfo {author} {\bibfnamefont {Y.}~\bibnamefont {Yao}},\ }\bibfield  {title} {\bibinfo {title} {Metalization of topological insulators},\ }\href {https://doi.org/10.48550/arXiv.2604.26698} {\bibfield  {journal} {\bibinfo  {journal} {arXiv preprint arXiv:2604.26698}\ } (\bibinfo {year} {2026}{\natexlab{b}})}\BibitemShut {NoStop}%
\bibitem [{\citenamefont {Zhang}\ \emph {et~al.}(2026{\natexlab{c}})\citenamefont {Zhang}, \citenamefont {Feng}, \citenamefont {Liu}, \citenamefont {Feng},\ and\ \citenamefont {Yao}}]{zhang2026theory}%
  \BibitemOpen
  \bibfield  {author} {\bibinfo {author} {\bibfnamefont {X.~P.}\ \bibnamefont {Zhang}}, \bibinfo {author} {\bibfnamefont {Y.~Q.}\ \bibnamefont {Feng}}, \bibinfo {author} {\bibfnamefont {H.}~\bibnamefont {Liu}}, \bibinfo {author} {\bibfnamefont {W.~X.}\ \bibnamefont {Feng}},\ and\ \bibinfo {author} {\bibfnamefont {Y.~G.}\ \bibnamefont {Yao}},\ }\bibfield  {title} {\bibinfo {title} {Theory of quantum decoherence and its application to anomalous \text{H}all effect},\ }\href {https://arxiv.org/abs/2603.29690} {\bibfield  {journal} {\bibinfo  {journal} {arXiv preprint arXiv:2603.29690}\ } (\bibinfo {year} {2026}{\natexlab{c}})}\BibitemShut {NoStop}%
\bibitem [{\citenamefont {Zhang}\ \emph {et~al.}(2026{\natexlab{d}})\citenamefont {Zhang}, \citenamefont {Feng}, \citenamefont {Feng},\ and\ \citenamefont {Yao}}]{zhang2026theoryti}%
  \BibitemOpen
  \bibfield  {author} {\bibinfo {author} {\bibfnamefont {X.-P.}\ \bibnamefont {Zhang}}, \bibinfo {author} {\bibfnamefont {Y.~Q.}\ \bibnamefont {Feng}}, \bibinfo {author} {\bibfnamefont {W.}~\bibnamefont {Feng}},\ and\ \bibinfo {author} {\bibfnamefont {Y.}~\bibnamefont {Yao}},\ }\bibfield  {title} {\bibinfo {title} {Theory of quantum decoherence in macroscopic topological insulators},\ }\href {http://arxiv.org/abs/2604.27946} {\bibfield  {journal} {\bibinfo  {journal} {arXiv preprint arXiv:2604.27946}\ } (\bibinfo {year} {2026}{\natexlab{d}})}\BibitemShut {NoStop}%
\bibitem [{\citenamefont {Vassent}\ \emph {et~al.}(1996)\citenamefont {Vassent}, \citenamefont {Dynna}, \citenamefont {Marty}, \citenamefont {Gilles},\ and\ \citenamefont {Patrat}}]{Vassent_1996}%
  \BibitemOpen
  \bibfield  {author} {\bibinfo {author} {\bibfnamefont {J.~L.}\ \bibnamefont {Vassent}}, \bibinfo {author} {\bibfnamefont {M.}~\bibnamefont {Dynna}}, \bibinfo {author} {\bibfnamefont {A.}~\bibnamefont {Marty}}, \bibinfo {author} {\bibfnamefont {B.}~\bibnamefont {Gilles}},\ and\ \bibinfo {author} {\bibfnamefont {G.}~\bibnamefont {Patrat}},\ }\bibfield  {title} {\bibinfo {title} {A study of growth and the relaxation of elastic strain in {MgO} on {Fe(001)}},\ }\href {https://doi.org/10.1063/1.363626} {\bibfield  {journal} {\bibinfo  {journal} {J. Appl. Phys.}\ }\textbf {\bibinfo {volume} {80}},\ \bibinfo {pages} {5727} (\bibinfo {year} {1996})}\BibitemShut {NoStop}%
\bibitem [{\citenamefont {Gao}\ \emph {et~al.}(2015)\citenamefont {Gao}, \citenamefont {Dong}, \citenamefont {Jia}, \citenamefont {Xue}, \citenamefont {Herfort},\ and\ \citenamefont {Brandt}}]{gao2015inplane}%
  \BibitemOpen
  \bibfield  {author} {\bibinfo {author} {\bibfnamefont {C.~X.}\ \bibnamefont {Gao}}, \bibinfo {author} {\bibfnamefont {C.~H.}\ \bibnamefont {Dong}}, \bibinfo {author} {\bibfnamefont {C.~L.}\ \bibnamefont {Jia}}, \bibinfo {author} {\bibfnamefont {D.~S.}\ \bibnamefont {Xue}}, \bibinfo {author} {\bibfnamefont {J.}~\bibnamefont {Herfort}},\ and\ \bibinfo {author} {\bibfnamefont {O.}~\bibnamefont {Brandt}},\ }\bibfield  {title} {\bibinfo {title} {In-plane sixfold symmetry for {$\ensuremath{\alpha}$-Fe(110)} on {GaN(0001)}: {Measurement of the cubic anisotropy constant ${K}_{3}$ of Fe}},\ }\href {https://doi.org/10.1103/PhysRevB.92.094404} {\bibfield  {journal} {\bibinfo  {journal} {Phys. Rev. B}\ }\textbf {\bibinfo {volume} {92}},\ \bibinfo {pages} {094404} (\bibinfo {year} {2015})}\BibitemShut {NoStop}%
\bibitem [{\citenamefont {Zeng}\ \emph {et~al.}(2020{\natexlab{a}})\citenamefont {Zeng}, \citenamefont {Ren}, \citenamefont {Li}, \citenamefont {Zeng}, \citenamefont {Jia}, \citenamefont {Miao}, \citenamefont {Hoffmann}, \citenamefont {Zhang}, \citenamefont {Wu},\ and\ \citenamefont {Yuan}}]{PhysRevLett.125.097201}%
  \BibitemOpen
  \bibfield  {author} {\bibinfo {author} {\bibfnamefont {F.~L.}\ \bibnamefont {Zeng}}, \bibinfo {author} {\bibfnamefont {Z.~Y.}\ \bibnamefont {Ren}}, \bibinfo {author} {\bibfnamefont {Y.}~\bibnamefont {Li}}, \bibinfo {author} {\bibfnamefont {J.~Y.}\ \bibnamefont {Zeng}}, \bibinfo {author} {\bibfnamefont {M.~W.}\ \bibnamefont {Jia}}, \bibinfo {author} {\bibfnamefont {J.}~\bibnamefont {Miao}}, \bibinfo {author} {\bibfnamefont {A.}~\bibnamefont {Hoffmann}}, \bibinfo {author} {\bibfnamefont {W.}~\bibnamefont {Zhang}}, \bibinfo {author} {\bibfnamefont {Y.~Z.}\ \bibnamefont {Wu}},\ and\ \bibinfo {author} {\bibfnamefont {Z.}~\bibnamefont {Yuan}},\ }\bibfield  {title} {\bibinfo {title} {Intrinsic mechanism for anisotropic magnetoresistance and experimental confirmation in {${\mathrm{Co}}_{x}{\mathrm{Fe}}_{1\ensuremath{-}x}$ Single-Crystal Films}},\ }\href {https://doi.org/10.1103/PhysRevLett.125.097201} {\bibfield  {journal} {\bibinfo  {journal} {Phys. Rev. Lett.}\ }\textbf {\bibinfo {volume} {125}},\ \bibinfo
  {pages} {097201} (\bibinfo {year} {2020}{\natexlab{a}})}\BibitemShut {NoStop}%
\bibitem [{\citenamefont {Zeng}\ \emph {et~al.}(2020{\natexlab{b}})\citenamefont {Zeng}, \citenamefont {Zhou}, \citenamefont {Jia}, \citenamefont {Shi}, \citenamefont {Huo}, \citenamefont {Zhang},\ and\ \citenamefont {Wu}}]{Zeng_2020}%
  \BibitemOpen
  \bibfield  {author} {\bibinfo {author} {\bibfnamefont {F.~L.}\ \bibnamefont {Zeng}}, \bibinfo {author} {\bibfnamefont {C.}~\bibnamefont {Zhou}}, \bibinfo {author} {\bibfnamefont {M.~W.}\ \bibnamefont {Jia}}, \bibinfo {author} {\bibfnamefont {D.}~\bibnamefont {Shi}}, \bibinfo {author} {\bibfnamefont {Y.}~\bibnamefont {Huo}}, \bibinfo {author} {\bibfnamefont {W.}~\bibnamefont {Zhang}},\ and\ \bibinfo {author} {\bibfnamefont {Y.~Z.}\ \bibnamefont {Wu}},\ }\bibfield  {title} {\bibinfo {title} {Strong current-direction dependence of anisotropic magnetoresistance in single crystalline {Fe/GaAs(110)} films},\ }\href {https://doi.org/10.1016/j.jmmm.2019.166204} {\bibfield  {journal} {\bibinfo  {journal} {J. Magn. Magn. Mater.}\ }\textbf {\bibinfo {volume} {499}},\ \bibinfo {pages} {166204} (\bibinfo {year} {2020}{\natexlab{b}})}\BibitemShut {NoStop}%
\end{thebibliography}%

\onecolumngrid
\vspace{1em}
\begin{center}
	\textbf{\large End Matter}
\end{center}
\vspace{1em}
\twocolumngrid

\section*{Appendix A: Epitaxial growth and structural characterization}
The Fe$_{85}$Mn$_{15}$ films were epitaxially grown on MgO(001) substrates by the molecular beam epitaxy (MBE) system. Prior to growth, the MgO substrates were chemically cleansed, water desorbed, and then transferred to the deposition chamber. Then the substrates were thermally cleaned, followed by the deposition of Fe$_{85}$Mn$_{15}$ films at 100 \textcelsius, with a base pressure of $\thicksim$10$^{-7}$ Pa. After the substrates cooled down to room temperature, a 3 nm-thick Al was capped to prevent oxidation. The growth in MBE was monitored $in$ $situ$ by reflection high-energy electron diffraction (RHEED). The crystal structure and thickness were characterized by high-resolution X-ray diffraction (HRXRD), and magnetic properties were measured using a superconducting quantum interference device (SQUID). For transport measurements, the films were patterned into Hall bars aligned along the [100] and [110] directions, corresponding to angles of $\theta = 0^\circ$ and $\theta = 45^\circ$, respectively. All transport properties were measured in a physical property measurement system (PPMS) using the standard Hall-bar method. Detailed configuration information of the two Hall-bar devices is provided in Supplemental Note S1 \cite{SM}.

\begin{figure}[htbp]
	\centering
	\includegraphics[width=8.5cm]{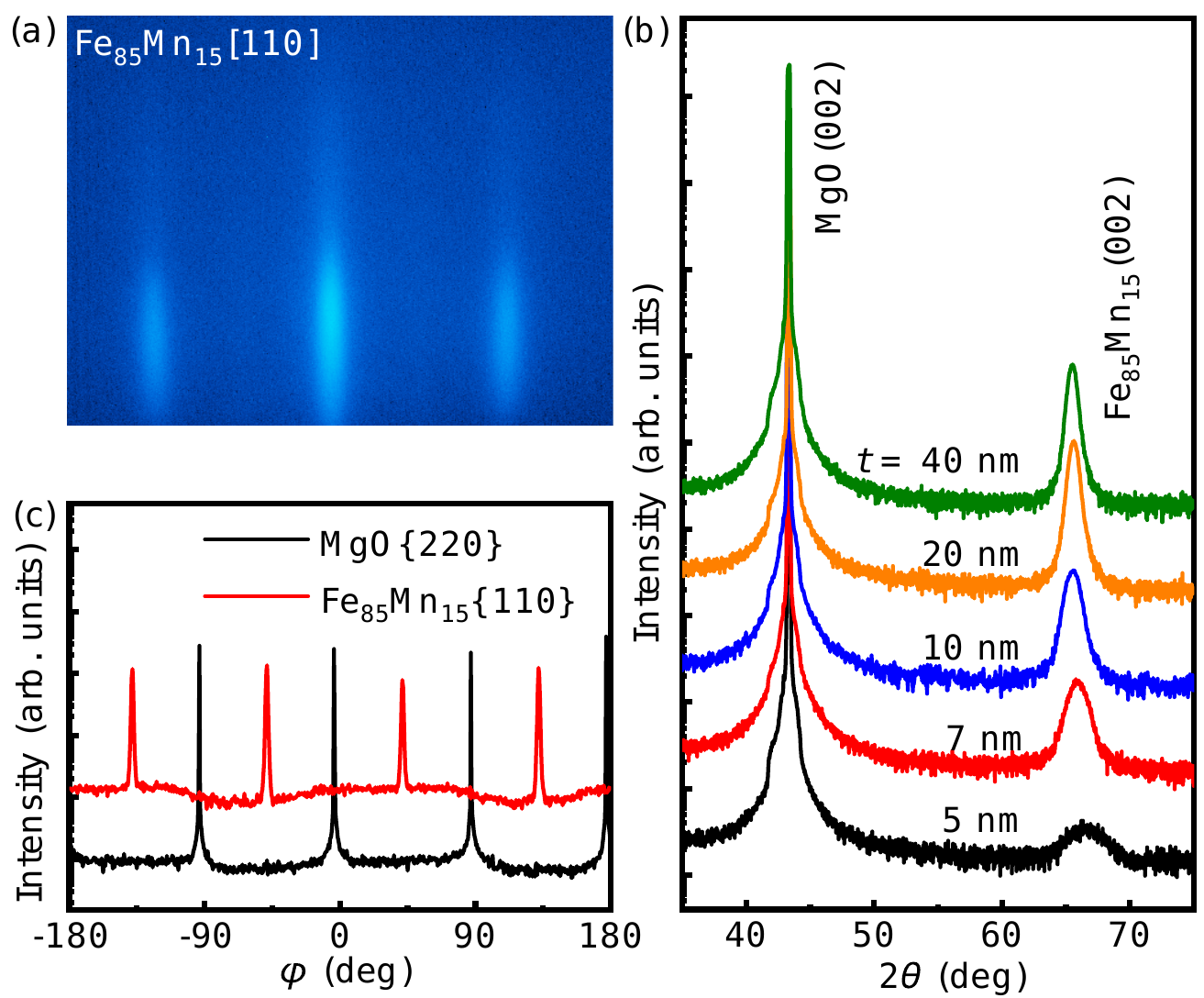}
	\caption{Characterization of the crystal structure and crystalline quality of Fe$_{85}$Mn$_{15}$ films grown on the MgO(001) substrates. (a) RHEED pattern of the 10 nm-thick Fe$_{85}$Mn$_{15}$  films taken along [110] direction. (b) Symmetric HRXRD $\theta$-$2\theta$ patterns of the films with $t$ = 5, 7, 10, 20, and 40 nm, where the $t$ indicates the thickness of the films. (c) Typical HRXRD azimuthal  $\varphi$-scans of $\mathrm{Fe}_{85}\mathrm{Mn}_{15}\{\mathrm{110}\}$ and $\mathrm{MgO}\{\mathrm{220}\}$ planes.}
	\label{Fig_A1}
\end{figure}

The RHEED pattern of the 10 nm-thick Fe$_{85}$Mn$_{15}$ surface, taken along the [110] direction, is shown in Fig. \ref{Fig_A1}\textcolor{red}{(a)}. The sharp streaky pattern exhibits the high epitaxial crystal quality and smooth surface morphology of the  films. The symmetric HRXRD $\theta$-$2\theta$ scans of well-defined Fe$_{85}$Mn$_{15}$ (002) and MgO (002) reflections are shown in Fig. \ref{Fig_A1}\textcolor{red}{(b)}. Notably, the Fe$_{85}$Mn$_{15}$ (002) reflections gradually shift to smaller angles as the film thickness increases. This observation is indicative of the relaxation of elastic strain induced by the lattice mismatch between the MgO substrate and the epilayer \cite{Vassent_1996,gao2015inplane}. As the growth proceeds, the stress is steadily released, causing the out-of-plane lattice parameter to evolve toward the bulk value. In addition, the skew-geometry HRXRD $\varphi$-scans of the $\mathrm{Fe}_{85}\mathrm{Mn}_{15}\{\mathrm{110}\}$ and the $\mathrm{MgO}\{\mathrm{220}\}$ in Fig. \ref{Fig_A1}\textcolor{red}{(c)} confirm a cube-on-cube epitaxial relationship rotated by $45^\circ$ in-plane,  $i.e$., $\mathrm{Fe}_{85}\mathrm{Mn}_{15}(001)[110] \parallel \mathrm{MgO}(001)[100]$. Collectively, these results demonstrate the successful growth of high-quality single crystal Fe$_{85}$Mn$_{15}$ films with thickness-dependent lattice strain. 

\section*{Appendix B: The extended vector-order theory applied to transverse resistivity}
To further assess the internal consistency of the extended vector-order theory, we extend the analysis to the transverse resistivity. In direct analogy to the longitudinal resistivity $\rho_{xx}$ in Eq.~\eqref{eq:ext.the.rho_xx}, the transverse resistivity $\rho_{xy}$ can be written as
\begin{align}
\rho_{xy} &= \vec{E} \cdot \hat{y}/\vec{J} \notag \\
&= \left( A_0 m_x m_y + A_4 n_{1x} n_{1y} + A_5 n_{2x} n_{1y} + B_0 m_z \right) \notag \\
&\quad + A_1 \left( m_x n_{1y} + n_{1x} m_y \right) + A_2 \left( m_x n_{2y} + n_{2x} m_y \right) + B_3 \notag \\
&\quad + B_4 \left( m_x n_{1y} - m_y n_{1x} \right) + B_5 \left( m_x n_{2y} - m_y n_{2x} \right) \notag \\
&\quad + A_7 \left( n_{1x} n_{2y} + n_{2x} n_{1y} \right) + C_0.
\label{eq:ext.the.rho_xy}
\end{align}
Following a straightforward but lengthy algebraic derivation (see Supplemental Note S6 \cite{SM}), the angular dependences of $\rho_{xy}$ are obtained as
\begin{align}
\rho_{xy}(\alpha) &= \rho_1 \sin 2\alpha - \rho_2 \sin(2\alpha + 4\theta) - \rho_6 \cos(4\alpha + 4\theta), \label{eq:ext.the.rho_xy-alpha} \\
\rho_{xy}(\beta) &= \left(\rho_7 + \frac{3}{4}\rho_{13} + \rho_{14}\right)\cos \beta + \left(\rho_8 + \frac{1}{4}\rho_{13}\right)\cos 3\beta, \label{eq:ext.the.rho_xy-beta} \\
\rho_{xy}(\gamma) &= \left(\rho_7 + \frac{3}{4}\rho_{13} + \rho_{14}\right)\cos \gamma + \left(\rho_8 + \frac{1}{4}\rho_{13}\right)\cos 3\gamma. \label{eq:ext.the.rho_xy-gamma}
\end{align}

\begin{figure}[htbp]
	\centering
	\includegraphics[width=8.5 cm]{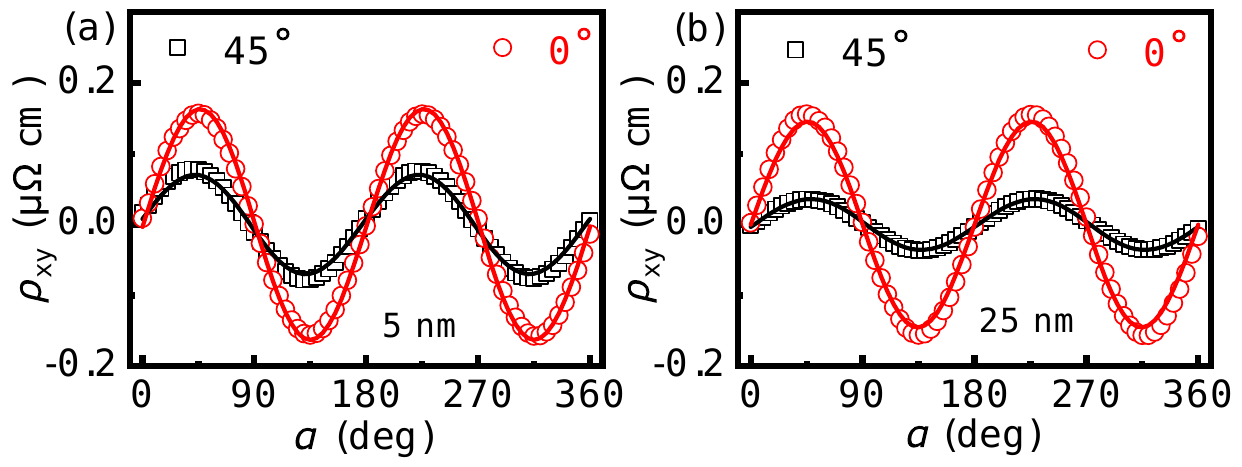}
	\caption{Planar Hall resistivity $\rho_{xy}$ of Fe$_{85}$Mn$_{15}$ films with thicknesses of (a) 5 nm and (b) 25 nm, measured at 300 K under a 9 T magnetic field. The magnetic field rotates in the $xy$ plane with angle $\alpha$ for $\theta=0^\circ$ (red circles) and $45^\circ$ (black squares). Solid lines are fits to Eq. \eqref{eq:ext.the.rho_xy-alpha}.}
	\label{Fig_A2}
\end{figure}

Since the out-of-plane transverse resistivity in Eqs.~\eqref{eq:ext.the.rho_xy-beta} and \eqref{eq:ext.the.rho_xy-gamma} contains several contributions that cannot be cleanly disentangled experimentally, we use the in-plane planar Hall effect (PHE) as an auxiliary check. Our theory predicts that an out-of-plane lattice strain $\vec{\varepsilon}$ does not modify in-plane transverse transport; therefore, the PHE should reduce to the original cubic form, with the dominant twofold term governed solely by $\rho_1$ and $\rho_2$ in Eq. \eqref{eq:ext.the.rho_xy-alpha}. As shown in Figs. \ref{Fig_A2}\textcolor{red}{(a)} and \ref{Fig_A2}\textcolor{red}{(b)}, the experimental data for the 5-nm and 25-nm-thick films at $\theta=0^\circ$ and $\theta=45^\circ$ (after background subtraction and normalization by a factor of 1.15 to account for finite electrode-size effects \cite{PhysRevLett.125.097201,Zeng_2020,miao2024anisotropic}) agree well with the analytical fits. This agreement provides an independent validation of the extended vector-order theory for generic galvanomagnetic effects in strained cubic systems.

\end{document}